\documentclass[aps,pre,onecolumn,superscriptaddress,nofootinbib,longbibliography,amsmath,amssymb]{revtex4-2}

\usepackage[T1]{fontenc}
\usepackage[utf8]{inputenc}
\usepackage{lmodern}
\usepackage[expansion=false]{microtype}
\usepackage{amsmath,amssymb,amsfonts,bm,mathtools}
\usepackage{graphicx}
\usepackage{booktabs}
\usepackage{array}
\usepackage{enumitem}
\usepackage{xcolor}
\usepackage[colorlinks=true,linkcolor=blue,citecolor=blue,urlcolor=blue]{hyperref}
\usepackage{tikz}
\usetikzlibrary{arrows.meta,positioning,calc,decorations.pathmorphing}

\newcommand{\TCA}{\ensuremath{\mathrm{TCA}}}
\newcommand{\rTCA}{\ensuremath{\mathrm{rTCA}}}
\newcommand{\COtwo}{\ensuremath{\mathrm{CO}_{2}}}

\newcommand{\kBT}{\ensuremath{k_{\mathrm B}T}}
\newcommand{\dd}{\mathrm{d}}
\newcommand{\ee}{\mathrm{e}}
\newcommand{\avg}[1]{\left\langle #1 \right\rangle}

\newcommand{\Lam}{\ensuremath{\Lambda_{0}}}
\newcommand{\leak}{\ensuremath{\ell}}

\begin{document}

\title{Statistical mechanics of the Krebs cycle reversal}

\author{Sahraoui Chaieb}
\email{sahraoui.chaieb@gmail.com}
\altaffiliation[Present address: ]{Laboratory for Complex Systems, Takano 20-3, Kamakura, Japan}
\affiliation{Laboratory for Materials and Structures, Institute of Innovative Research,
Tokyo Institute of Technology, 4259 Nagatsuta-cho, Midori-ku, Yokohama 226-8501, Japan}

\author{Romain Attal}
\affiliation{Cit\'e des Sciences et de l'Industrie, 30 avenue Corentin Cariou, 75019 Paris, France}

\date{\today}

\begin{abstract}
A driven chemical cycle can reverse its direction of circulation. We ask whether
this reversal is a nonequilibrium phase transition, with the cycle current as the
order parameter. An example is the tricarboxylic acid (Krebs) cycle, whose
reversal by elevated \COtwo{} can appear switch-like. We model the cycle as an
open autocatalytic ring with feed, leakage and a reducing drive. At fixed rates,
the convexity of the large-deviation rate function excludes the coexistence of
states with opposite cycle currents. This conclusion holds at any coupling
strength when a stable slow variable is eliminated adiabatically. Each reductive
turn adds one intermediate to the ring. At steady state, the cycle therefore runs
reductively when leakage exceeds the feed and oxidatively when the feed exceeds
leakage. We prove that the steady state is unique at fixed drive, and a numerical
parameter sweep finds a single steady state and no hysteresis. In this model, the
reversal is a smooth crossover, not a phase transition. The reaction currents
change sign in succession, and the \COtwo{} level at which the cycle current
vanishes scales as the $-3/2$ power of the reducing drive.
\end{abstract}
\maketitle

\section{Introduction}
\label{sec:intro}

In aerobic organisms, the tricarboxylic acid (TCA) cycle oxidizes carbon
\cite{Lehninger1965,Lehninger2013}. In some bacteria, the same cycle runs in
reverse and fixes carbon. Evans, Buchanan and Arnon identified
ferredoxin-dependent carbon reduction in a photosynthetic bacterium
\cite{Evans1966}. Since then, the reductive cycle has been considered a
candidate for an ancient autotrophic core. Whether it is ancestral remains
an open question.
The pathway is widespread and thermodynamically feasible
\cite{Berg2010,Fuchs2011,SmithMorowitz2004,BraakmanSmith2012}.
More generally, reaction energetics and the chemistry of carboxylation
constrain which carbon-fixation pathways are possible \cite{BarEven2012}.
Smith and Morowitz argue that the oxidative cycle derived from an ancestral
reductive cycle after the rise of oxygen \cite[Ch.~4]{SmithMorowitz2016}. That
reversal is evolutionary and changes enzymes and cofactors. The reversal studied
here occurs at fixed reactions, under a change of environment.

Metals can promote consecutive reactions of the reductive cycle in the
absence of enzymes \cite{Muchowska2017}. Ferrous iron also promotes a
reaction network in which most TCA intermediates are both produced and
consumed \cite{Muchowska2019}. In living cells, citrate synthase, long
regarded as effectively irreversible, can operate in reverse at rates
sufficient to support autotrophic growth \cite{Mall2018}. A thermophilic
chemolithoautotroph can run the cycle in either direction \cite{Nunoura2018}.
Elevated \COtwo{} drives an oxidatively running network toward autotrophy,
and the change appears switch-like \cite{Steffens2021}. Does this apparent
sharpness signal a nonequilibrium phase transition, or can the cycle
current reverse smoothly?

In nonequilibrium statistical mechanics, Hill's cycle kinetics and Schnakenberg's
network theory showed that the steady state of a biochemical network is described
by currents around a basis of independent cycles, each driven by its cycle
affinity \cite{Hill1989,Schnakenberg1976}. Qian extended this description to open
chemical systems \cite{Qian2007,Qian2006}, and J\"ulicher, Ajdari and Prost applied
it to molecular motors \cite{Juelicher1997}. Stochastic thermodynamics added the
fluctuation theorems and the large-deviation theory of currents
\cite{Seifert2012,LebowitzSpohn1999,Touchette2009,Bertini2015}, which we use in
Sec.~\ref{sec:nogo} to ask whether two opposite currents can coexist. The
thermodynamics of chemical reaction networks, on which our model is built, was
formulated by Rao, Polettini and Esposito \cite{RaoEsposito2016,PolettiniEsposito2014}.
Smith and Morowitz proposed that the emergence of metabolism should be understood
as a sequence of nonequilibrium phase transitions, analyzed with the same
large-deviation methods \cite[Ch.~7]{SmithMorowitz2016}. Their worked example is an
autocatalytic network of one species with a first-order transition between a state
of low reaction rate and a state of high reaction rate. They also explained why
autocatalysis that is linear in the network catalyst does not produce such a
transition.

A metabolic cycle with $n$ intermediates can also be seen as a random walk on a
ring of $n$ sites. The sites are chemical states rather than positions in space
(see Sec.~\ref{sec:wellmixed} below), but the analysis is that of one-dimensional
transport, for which exact results date back to the early 1980s. Indeed,
Derrida solved the periodic one-dimensional hopping model exactly, obtaining the drift
velocity and the diffusion constant as explicit functions of all the hopping rates
\cite{Derrida1983}. For a metabolic cycle, the drift velocity divided by $n$ is the net turnover rate, the
number of turns completed per unit time. That result applies to a ring whose steps all have different rates, as in a
metabolic cycle, and it is used in Appendix~\ref{app:numerics} as an
independent check of the numerical methods. For a random chain, Derrida and
Pomeau showed that there is an extended region in which the drift velocity
vanishes in both directions and the displacement grows sublinearly with a
continuously varying exponent \cite{DerridaPomeau1982}. Sinai showed that the
unbiased quenched walk is localized and its displacement grows only as
$(\ln t)^2$ \cite{Sinai1982}. These anomalous transport phases, reviewed by
Bouchaud and Georges \cite{BouchaudGeorges1990}, are the nearest analogue in the
literature to a genuine phase structure in the motion of a walker on a chain.
In them the drift vanishes, whereas a first-order reversal would require two
drift directions to coexist. The \emph{direction} of a cycle is not treated as an order parameter in any of
these works, although it would have to be one if the reversal were a phase transition.

Much of the modeling of metabolic cycles has focused on their stability
and viability \cite{Steuer2006,JainKrishna1998}. Reznik and Segr\`e found
numerically that simple cycles are stable over a broad range of kinetic
parameters, whereas autocatalytic cycles are stable only over restricted
ranges \cite{ReznikSegre2010}. Subsequent analytical work supported this
finding \cite{Reznik2013}. Barenholz and co-workers showed that
autocatalytic cycles impose specific constraints on enzyme kinetics at
flux branch points \cite{Barenholz2017}. These stability analyses leave
open what selects the direction of circulation and what role fluctuations
play in reversal.

Sumi and Harada addressed the direction of circulation in a kinetic model
of the reductive cycle in two bacteria \cite{Sumi2021}. They found that
sustained reductive flux requires replenishment of the first intermediate
in their model. With an external source of carbon, part of the cycle runs
oxidatively while the rest remains reductive. Their steady-state fluxes
thus reveal the directions of individual reactions but leave open whether
the cycle current changes continuously through reversal.

In our earlier dynamical-systems model \cite{DynamicalReversal},
autocatalytic regeneration of the reduced carrier gives rise to a
saddle-node fold as \COtwo{} is varied. The reversal is hysteretic.
In the carbon-free limit, the criterion for the fold is exact and depends
only on the redox parameters. Within the hysteresis window, the two stable
redox states support opposite directions of circulation. This mechanism is
the exception identified in Sec.~\ref{sec:scope}. Here we ask whether the cycle chemistry alone, without a
bistable reductant, can produce a discontinuous reversal.

Autocatalysis is the central feature of the model. A carbon skeleton is the carbon backbone of a molecule, so that
each molecule of a cycle intermediate contains exactly one, whatever its number of
carbon atoms. In the reductive direction, citrate cleavage turns one skeleton into
two skeletons. In the random-walk description of the cycle each skeleton is a walker, and the
cycle therefore multiplies walkers rather than conserving them. Its population of
intermediates can grow, at a rate set by the competition between multiplication
and loss \cite{Blokhuis2020,Barenholz2017}. We take the loop-closing step to be
fully branching, meaning that every cleavage releases a second skeleton, which can
return to the ring. Section~\ref{sec:dial} describes what changes when only a
fraction of the cleavages release it.
We then consider how the answer depends on the network of reactions. A single ring has a single current, so
its direction is described by one number. Real metabolic networks contain several
interlocking cycles, each with its own current. We therefore test the general
results on networks of arbitrary topology.
We find that, in this model, the reversal is a smooth and reversible crossover.
This does not contradict the hysteretic reversal of Ref.~\cite{DynamicalReversal},
where the bistability originates in the reductant rather than in the cycle.

Section~\ref{sec:model} introduces the model. Section~\ref{sec:nogo} examines the
fluctuations of the current, first at fixed rates and then in the presence of a slow
variable, and states the limits in which a transition in the current could arise.
Section~\ref{sec:balance} derives the skeleton-balance identity and the condition it places
on coexisting states of opposite sign, and proves that the ring has a single steady state
at fixed reductant, and Sec.~\ref{sec:flip} computes the reversal
directly. Both computations are carried out in the deterministic limit of the model, where
a genuine transition would have to occur. Section~\ref{sec:conclusions} summarizes the results and proposes experiments,
in which \COtwo{} or the reductant is ramped up and down and isotope tracing
resolves the direction of individual steps. All
numerical values reported here are obtained by the methods described in
Appendix~\ref{app:numerics}.

\section{The autocatalytic model}
\label{sec:model}

\subsection{The closed Markov ring}

The reference model in most stochastic-thermodynamic treatments of biochemical
cycles is the closed Markov ring \cite{Schnakenberg1976,Hill1989,Qian2007}. It
describes a single walker that circulates among the states $X_1,\dots,X_n$ and is
never created or destroyed. This is not an adequate description of the
\TCA/\rTCA{} cycle, even in the absence of leakage. In the reductive direction a
turn starts from one molecule of oxaloacetate, fixes \COtwo{} along the way to
form citrate, and ends by cleaving citrate into oxaloacetate and acetyl-CoA. The
oxaloacetate starts the next turn, and the acetyl-CoA can be converted back into
oxaloacetate by fixing two more molecules of \COtwo{}. A complete turn therefore
turns one skeleton into two skeletons, instead of returning one walker to its
starting point. The number of walkers is not conserved, and their population can
grow, which is impossible in a closed Markov ring.

This multiplication is what makes the \rTCA{} cycle a carbon-fixation pathway
rather than a pathway that only rearranges carbon. It is also the defining
property of an autocatalytic core in the classification of Blokhuis, Lacoste and
Nghe, who identified the minimal reaction motifs that allow a network to multiply
its own members \cite{Blokhuis2020}. Nandan, Nghe and Unterberger showed that the
same cores are the minimal networks that grow at low concentration
\cite{Nandan2026}. The \rTCA{} cycle therefore belongs to the same class as self-sustaining reaction
networks and autocatalytic sets
\cite{Wachtershauser1990,Kauffman1986,HordijkSteel2004}, whose capacity to evolve
has been questioned \cite{Vasas2010}. 

\subsection{The open leaky ring}

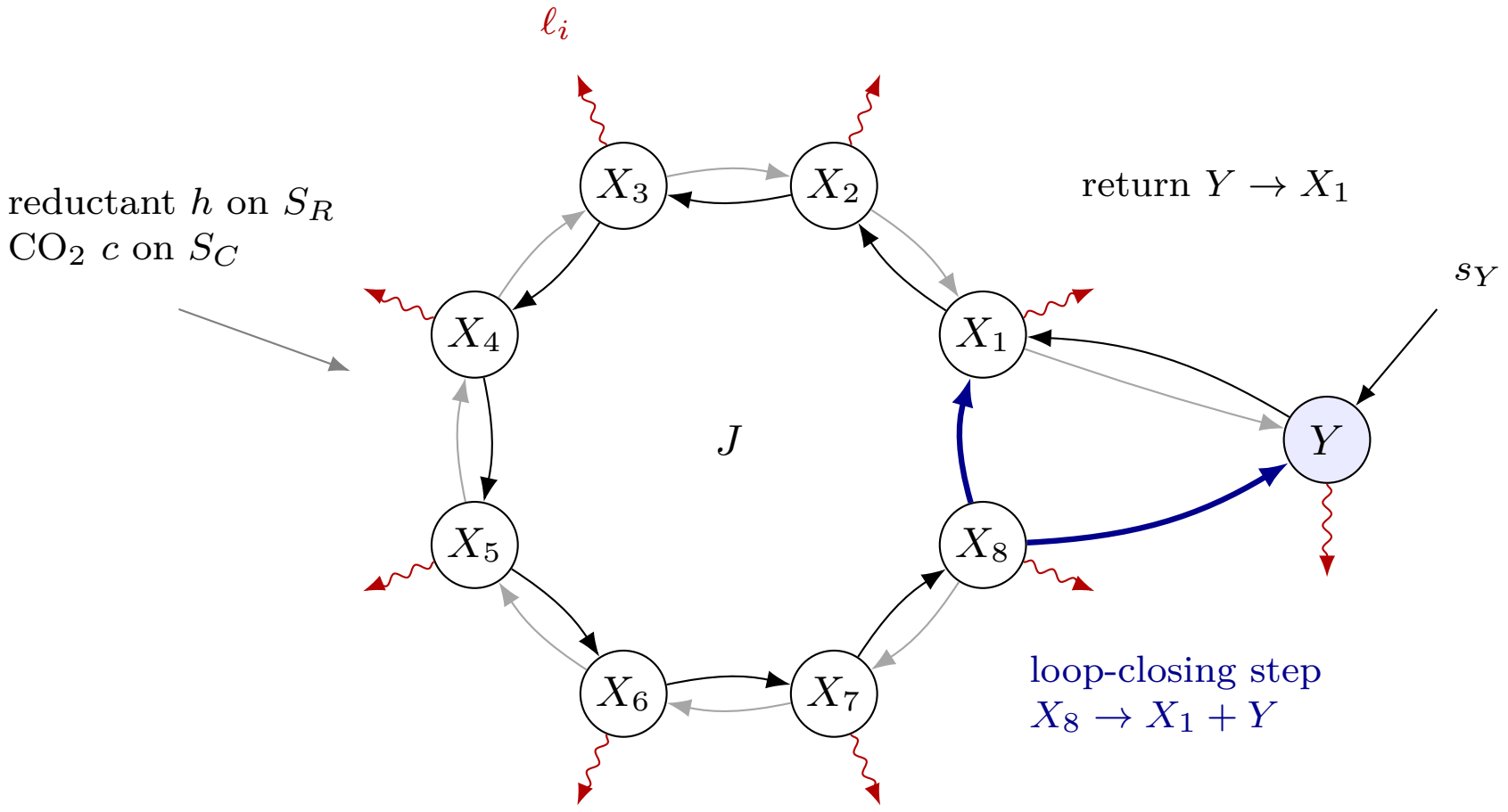
\begin{figure}[tb]
\centering
\begin{tikzpicture}[scale=1.02, every node/.style={font=\small}]
  \def\R{2.0}
  \foreach \i in {1,...,8} {
    \node[circle,draw,minimum size=0.64cm,fill=white,inner sep=0.5pt]
      (X\i) at ({22.5+45*(\i-1)}:\R) {$X_{\i}$};
  }
  \foreach \i/\j in {1/2,2/3,3/4,4/5,5/6,6/7,7/8} {
    \draw[-{Latex[length=1.8mm]}] (X\i) to[bend left=12] (X\j);
    \draw[-{Latex[length=1.8mm]},gray!70] (X\j) to[bend left=12] (X\i);
  }
  \foreach \i in {1,...,8} {
    \draw[-{Latex[length=1.6mm]},red!70!black,decorate,
          decoration={snake,amplitude=0.32mm,segment length=1.7mm,post length=1.1mm}]
      (X\i) -- ++({22.5+45*(\i-1)}:0.88);
  }
  \node[red!70!black,font=\footnotesize] at ({112.5}:3.28) {$\leak_i$};
  \node[circle,draw,minimum size=0.64cm,fill=blue!8,inner sep=0.5pt] (Y) at (4.35,0) {$Y$};
  \draw[-{Latex[length=2.2mm]},very thick,blue!55!black] (X8) to[bend left=16] (X1);
  \draw[-{Latex[length=2.2mm]},very thick,blue!55!black] (X8) to[bend right=14] (Y);
  \draw[-{Latex[length=1.8mm]}] (Y) to[bend right=14] (X1);
  \draw[-{Latex[length=1.8mm]},gray!70] (X1) to[bend right=2] (Y);
  \draw[-{Latex[length=1.6mm]},red!70!black,decorate,
        decoration={snake,amplitude=0.32mm,segment length=1.7mm,post length=1.1mm}]
    (Y) -- ++(0,-1.0);
  \draw[-{Latex[length=1.6mm]}] (5.15,0.95) -- (Y);
  \node[font=\footnotesize] at (5.45,1.2) {$s_Y$};
  \node[blue!55!black,align=left,font=\footnotesize] at (3.25,-1.85)
                {loop-closing step\\ $X_8\to X_1+Y$};
  \node[align=left,font=\footnotesize] at (3.55,1.85) {return $Y\to X_1$};
  \node[font=\small] at (0,0) {$J$};
  \draw[-{Latex[length=1.6mm]},gray] (-4.0,0.95) -- (-2.75,0.5);
  \node[align=left,font=\footnotesize] at (-4.05,1.55)
    {reductant $h$ on $S_R$\\ \COtwo{} $c$ on $S_C$};
\end{tikzpicture}
\caption{The open ring, drawn for the reference value $n=8$. The carbon
skeleton circulates on the ring $X_1,\dots,X_8$, with
reduction and carboxylation steps set by the reductant level $h$ and the \COtwo{}
activity $c$. The loop closes by a branching step (thick blue) that yields two skeletons
from one, which renders the network autocatalytic rather than a Markov ring, and
the exported skeleton $Y$ returns through a carboxylating step. Wavy arrows are
irreversible leaks $\leak_i$. The feed $s_Y$ adds $Y$. The signed ring
current $J$ is counted on the closing edge, positive in the oxidative sense, so that
$J<0$ means net carbon fixation.}
\label{fig:model}
\end{figure}

We study the open leaky autocatalytic ring shown in Fig.~\ref{fig:model}, referred to
below as the open ring. On-cycle states
$X_1,\dots,X_n$ hold the carbon skeleton. Reversible on-cycle steps are
\begin{equation}
X_i \xrightleftharpoons[o_i]{r_i} X_{i+1},
\qquad i=1,\dots,n-1,
\label{eq:oncycle}
\end{equation}
where $r_i$ and $o_i$ are the reductive and oxidative rate constants of step $i$,
with the convention that increasing index is the reductive direction. The loop-closing
step is the branching one,
\begin{equation}
X_n \xrightleftharpoons[o_c]{k_c} X_1 + Y,
\label{eq:closure}
\end{equation}
where $Y$ is the exported skeleton and $k_c$ and $o_c$ are the rate constants of cleavage
and of the reverse condensation. The return of $Y$ to the ring, which in the \rTCA{}
cycle is the carboxylation of the exported fragment and corresponds to the replenishment
of oxaloacetate found necessary in Ref.~\cite{Sumi2021}, is
\begin{equation}
Y \xrightleftharpoons[k_{ar}]{k_a} X_1
\label{eq:anaplerosis}
\end{equation}
with forward and reverse rate constants $k_a$ and $k_{ar}$. In the \rTCA{} cycle, $Y$ is acetyl-CoA, released with oxaloacetate when
citrate is cleaved, and the reductant is reduced ferredoxin or NAD(P)H.
Every species leaks irreversibly out of the cycle, with leak rates $\leak_i$ and $\leak_Y$,
\begin{equation}
X_i \xrightarrow{\leak_i} \varnothing,
\qquad
Y \xrightarrow{\leak_Y} \varnothing,
\label{eq:leak}
\end{equation}
which represent side reactions, hydrolysis, decarboxylation, adsorption, export, dilution
by growth, and drainage into biosynthesis. A feed adds $Y$,
$\varnothing\to Y$ at rate $s_Y$, and a reductant $R$ of concentration $h$ enters at
rate $F$ and relaxes at rate $\gamma$, so that in the absence of consumption it settles at
the environmental level $h_{\rm env}=F/\gamma$.

Reductant is consumed on the reducing steps, and \COtwo{} of activity $c$ is consumed on
the carboxylating steps. Writing $S_R$ and $S_C$ for those index sets,
\begin{equation}
r_i = k\,h^{[i\in S_R]}c^{[i\in S_C]},
\qquad
o_i = kq,
\qquad
k_a = k_a^0\,h\,c^{2},
\label{eq:rates}
\end{equation}
where $k$ is the base rate constant, $q$ a dimensionless reversibility, and the
bracket an indicator function, equal to $1$ if the condition holds and $0$
otherwise. In the reference ring of $n=8$ intermediates, the reducing steps are
$S_R=\{1,3,5,6\}$ and the carboxylating steps $S_C=\{5,6\}$, so that
$r_1=r_3=kh$, $r_5=r_6=khc$ and $r_2=r_4=r_7=k$. These are mass-action rate
constants for an open network \cite{PolettiniEsposito2014,RaoEsposito2016}. The
open ring combines the two forms of control of an open network distinguished in
Ref.~\cite{AvanziniEsposito2022}, with \COtwo{} held at fixed activity and the feed
imposed as a rate. Reductant and \COtwo{} are co-substrates of the steps that consume them. Each
enters the forward rate to the power of the number of its molecules that the step
consumes, which gives $k_a\propto hc^2$ for the return step.
The co-products of the reverse reactions are held at fixed
concentration and absorbed into $q$. This
mass-action form assumes that the enzymes are far from saturation, where a
Michaelis--Menten rate would no longer grow with $h$ or $c$. The use of a single
$k$ and $q$ for all steps is a simplification, since the analytical results of
Secs.~\ref{sec:nogo} and \ref{sec:balance} hold for arbitrary rates.

Let $x_i$ and $y$ be the concentrations of $X_i$ and $Y$, and write
$f_i=r_ix_i-o_ix_{i+1}$ for the net flux of on-cycle step $i$, $f_c=k_cx_n-o_cx_1y$ for that
of the loop-closing step and $f_a=k_ay-k_{ar}x_1$ for that of the return. The rate equations are
\begin{equation}
\begin{aligned}
\dot x_1 &= f_c+f_a-f_1-\leak_1x_1,\\
\dot x_i &= f_{i-1}-f_i-\leak_ix_i,\qquad 1<i<n,\\
\dot x_n &= f_{n-1}-f_c-\leak_nx_n,\\
\dot y &= f_c-f_a+s_Y-\leak_Yy,\\
\dot h &= F-\gamma h-\sum_{i\in S_R}f_i-f_a .
\end{aligned}
\label{eq:rateeqs}
\end{equation}
The reductant is consumed by the reducing steps and by the return step, and is restored
when these run in reverse. Without this exchange with the cycle, the reductant would relax
to $h_{\rm env}=F/\gamma$, which we call the environmental reductant level.

Local detailed balance is imposed on every reversible step
\cite{Seifert2012,RaoEsposito2016}. The ratio $r_i/o_i$ is then the exponential of
the step affinity, measured in units of \kBT, and the product of these ratios
around the loop is the exponential of the cycle affinity.
With chemical potentials of the ideal-dilute form, the affinity of a reducing
step contains $\ln h$ and that of a carboxylating step contains $\ln c$. This
gives the dependence of the rates on $h$ and $c$ in Eq.~\eqref{eq:rates}.
 The leak steps \eqref{eq:leak} are irreversible, because leaked material is not
recovered. They have no finite affinity, and their entropy production does not
enter the analysis \cite{PolettiniEsposito2014}.

With these sets, and with two carboxylations and one reduction in the return step,
a complete reductive turn fixes $\nu_C=4$ molecules of \COtwo{} and consumes
$\nu_R=5$ reducing equivalents. These are the stoichiometric numbers of the
\rTCA{} cycle to within the coarse graining. The remaining reference values are
$q=0.3$, $k_c=o_c=k_a^0=1$, $k_{ar}=0.05$ and $\gamma=5$, in units in which $k=1$,
with a uniform leak rate $\leak_i=\leak_Y=\leak=0.02$ and a feed $s_Y=0.02$. These
values are illustrative and are not fitted to measured kinetics. For the on-cycle
turnover numbers of $1$ to $10^{2}\,\mathrm{s}^{-1}$ quoted below
\cite{Wittig2018,Hauenstein2026}, the unit of time $1/k$ is $0.01$ to
$1\,\mathrm{s}$. The dependence of the results on the parameter values is
examined in Sec.~\ref{sec:flip}.

\subsection{Absence of a spatial coordinate and the well-mixed approximation}
\label{sec:wellmixed}
The model is a walk on chemical states and has no spatial coordinate. The classical
diagram of the cycle makes the same abstraction. It draws all the reactions in one
planar region of the matrix, where the position of a reaction has no physical meaning
\cite{Lehninger1965}. Smith and Morowitz stress a related point for the origin of metabolism. Order can
form in the graph of reactions even when the reactor is well mixed in physical space
\cite[Sec.~7.6.5]{SmithMorowitz2016}. In the model, this abstraction rests on a separation of
timescales \cite{DynamicalReversal}. Concentration gradients form only when a
metabolite reacts before it crosses the compartment. The relevant length is the
reaction--diffusion length $\sqrt{D/k}$, the distance a metabolite diffuses before it
reacts. The well-mixed description holds when this length exceeds the size $L$ of the
compartment or, equivalently, when the diffusion time $L^{2}/D$ is shorter than the
reaction time $1/k$.

For the mitochondrial matrix, the shortest dimension is $L\simeq0.5\,\mu\mathrm{m}$.
The diffusion coefficient of a small metabolite lies between
$D\simeq6\times10^{2}\,\mu\mathrm{m}^{2}\,\mathrm{s}^{-1}$ in dilute solution and
$D\simeq20\,\mu\mathrm{m}^{2}\,\mathrm{s}^{-1}$. The lower value, measured in the matrix
for the much larger green fluorescent protein \cite{Partikian1998}, is a conservative
bound. On-cycle turnover numbers range from $1$ to $10^{2}\,\mathrm{s}^{-1}$
\cite{Wittig2018,Hauenstein2026}. With $k$ identified with these turnover numbers, as
above, $\sqrt{D/k}$ exceeds the half-width $L/2$ by a factor between about $2$ and
$10^{2}$. The well-mixed description is therefore a good approximation over most of the
range. It is marginal only for the fastest turnover combined with the lower bound on
$D$. In a prebiotic compartment, nonenzymatic rates are slower by orders of magnitude,
and $\sqrt{D/k}$ is longer by the square root of that factor.

Spatial structure would not invalidate the proposition of Sec.~\ref{sec:admissible}.
Discretizing space into $M$ cells and allowing metabolites to hop between them gives,
for a single walker, a Markov process on $nM$ states. This process remains finite and
irreducible, with fixed rates. Hopping between cells adds independent cycles, and the
local result of Sec.~\ref{sec:general} does not depend on their number. These
statements concern a single walker. They do not exclude nonlinear reaction--diffusion
instabilities in a population of molecules. Nor do they exclude the limit $M\to\infty$
taken together with quenched disorder, discussed in Sec.~\ref{sec:admissible}.

\subsection{Full branching and the growth rate}
\label{sec:growth}

In the loop-closing step \eqref{eq:closure}, every cleavage returns one skeleton, $X_1$,
to the ring and releases a second one, $Y$, which then either returns to the ring or
leaks. We call this case \emph{full branching}. All results of this paper are obtained
for it, and Sec.~\ref{sec:dial} states what changes when only a fraction of the
cleavages release $Y$.

Because each reductive turn adds one skeleton, a small population of intermediates can
grow. At vanishing feed and fixed $h$, the rate equations linearized about the empty
state define a growth rate $\Lam(h,c)$. It is the largest eigenvalue of the linearized
matrix without the leak terms, and it is positive. A uniform leak shifts every
eigenvalue by $-\leak$, so that the cycle grows faster than it leaks when $\leak<\Lam$.

\subsection{The chemical master equation}
\label{sec:cme}

Let $\bm N=(N_1,\dots,N_n,N_Y)$ be the numbers of molecules of each species and $\Omega$ the
reaction volume. Each reaction $\rho$ is characterized by a stoichiometric vector
$\bm\nu_\rho$, the change in $\bm N$ when it occurs once, and by a propensity (transition rate)
$a_\rho(\bm N)$, defined such that $a_\rho(\bm N)\,\dd t$ is the probability that it occurs
once in the interval $\dd t$ \cite{Gillespie1977,vanKampen2007}. The probability
$P(\bm N,t)$ then obeys the chemical master equation
\begin{equation}
\frac{\partial P(\bm N,t)}{\partial t}
=\sum_{\rho}\Big[a_\rho(\bm N-\bm\nu_\rho)P(\bm N-\bm\nu_\rho,t)-a_\rho(\bm N)P(\bm N,t)\Big].
\label{eq:cme}
\end{equation}
The reactions and their propensities, or transition rates, are those of Eqs.~\eqref{eq:oncycle} to
\eqref{eq:leak} and the feed, namely $r_iN_i$ and $o_iN_{i+1}$ on the cycle, $k_cN_n$ for
the cleavage, $o_cN_1N_Y/\Omega$ for the reverse condensation, $k_aN_Y$ and $k_{ar}N_1$ for
the return, $\ell_iN_i$ for the leaks, and $\Omega s_Y$ for the feed.
Equation~\eqref{eq:cme} defines the stochastic dynamics of the open ring at fixed $h$ and
$c$. Its realizations are sampled by the Gillespie algorithm \cite{Gillespie1977} in
Sec.~\ref{sec:balance}.

Because the loop-closing step branches, the number of skeletons is not conserved. The state space of
Eq.~\eqref{eq:cme} is $\mathbb{N}^{n+1}$, and $\Omega$ plays the role of a system size. The
single-walker master equation of the closed Markov ring, whose state space is
$\{1,\dots,n\}$, therefore does not apply. The rate equations \eqref{eq:rateeqs} are the
limit $\Omega\to\infty$ of Eq.~\eqref{eq:cme}, with the reductant treated as a further
deterministic variable.

\subsection{Order parameters}

Two scalar quantities are natural candidates for the order parameter of the open ring. The first
measures the direction of the cycle. It is the signed current through the closing step,
\begin{equation}
J = o_c\,x_1y - k_c\,x_n ,
\label{eq:Jdef}
\end{equation}
written in terms of the concentrations $x_i=N_i/\Omega$ and $y=N_Y/\Omega$ and taken
positive in the oxidative direction, so that $J<0$ corresponds to net carbon fixation.
Because $J$ is defined on a single step, leakage makes it differ in general from the
currents on the other steps, and Sec.~\ref{sec:flip} shows that these currents need not
share its sign. The second candidate measures the size of the cycle rather than its
direction. It is the skeleton pool, the total concentration of cycle intermediates and
of the exported product,
\begin{equation}
z = \sum_{i=1}^{n}x_i + y ,
\label{eq:zdef}
\end{equation}
which counts molecules and not carbon atoms.

Because the reversal is a change in the sign of $J$, a description of it as a phase
transition would require $J$ to be an order parameter, with a Landau functional in $J$
possessing two minima of opposite sign.

\paragraph*{Rationale for testing a Landau functional.}
 In equilibrium the phases of a system are the minima of a free-energy
functional, and Landau theory represents that functional as a polynomial in the order
parameter \cite{landau1980statistical_ch14}. A driven steady state is not the minimum of a free energy
\cite{Seifert2012,Bertini2015}. When the empirical current obeys a large-deviation
principle, $P_t(J)\sim\ee^{-tI(J)}$, the rate function $I$ takes the role that the
free energy has in equilibrium \cite{Touchette2009,Bertini2015}. The observation time $t$
 takes the role of the volume, and the typical current that of
the equilibrium state. A Landau polynomial in $J$ 
is then an expansion of the rate function $I(J)$. It asserts that $I(J)$ possesses two minima, 
which is what a first-order transition
between oxidative and reductive operation would require. In Sec.~\ref{sec:nogo} we obtain 
the rate function $I(J)$ and examine whether it can
possess two minima and in which limits a transition in the current could arise.

\section{Fluctuations of the current and feedback from a slow variable}
\label{sec:nogo}

\subsection{The current at fixed rates}
\label{sec:admissible}

We first consider a network with a finite number of states and fixed rates.

\paragraph*{Proposition.}
Let the dynamics be a finite-state, irreducible, continuous-time Markov process with fixed
positive rates, and let $\bm Q_t$ be any vector of integrated cycle currents. Then the
scaled cumulant generating function \cite{Touchette2009,LebowitzSpohn1999}
\begin{equation}
\psi(\bm s)=\lim_{t\to\infty}\frac{1}{t}\ln\big\langle \ee^{\bm s\cdot\bm Q_t}\big\rangle
\label{eq:scgf_def}
\end{equation}
is convex and real-analytic. By the G\"artner--Ellis theorem \cite{Touchette2009}, the
current $\bm J=\bm Q_t/t$ obeys a large-deviation principle,
$P_t(\bm J)\sim\ee^{-tI(\bm J)}$. Its rate function is the Legendre--Fenchel transform
of $\psi$,
\begin{equation}
I(\bm J)=\sup_{\bm s}\big[\bm s\cdot\bm J-\psi(\bm s)\big].
\label{eq:legendre}
\end{equation}
The rate function $I$ is convex and has a unique minimum, at the mean current
$\bm J_{\rm typ}=\nabla\psi(\bm 0)$, which we call the typical current. In a finite
network with fixed rates, the long-time current therefore has a single typical value.

\paragraph*{Proof.}
The function $\psi$ is the limit of the logarithm of a moment generating function. Such a
logarithm is convex for any dynamics, and so is its limit. To show that $\psi$ is also
analytic, we write the master equation as $\dd\bm p/\dd t=W\bm p$. The generator $W$ has
the transition rates off the diagonal and minus the escape rates on the diagonal. We
multiply each off-diagonal rate by $\ee^{s}$ if the transition advances the cycle by one
step and by $\ee^{-s}$ if it moves the cycle back by one step. The largest eigenvalue of
the resulting matrix $W_s$, known as the tilted generator, is $\psi(s)$
\cite{Touchette2009,LebowitzSpohn1999}. With several cycles, each cycle has its own
counting variable, and $s$ becomes the vector $\bm s$. The tilted rates remain positive,
so $W_s$ remains irreducible. The Perron--Frobenius theorem then states that its largest
eigenvalue is real and nondegenerate, and a nondegenerate eigenvalue is an analytic
function of $\bm s$. A singularity of $\psi$ would require two eigenvalues to cross, as
the leading eigenvalues of a transfer matrix do at a phase transition, and no crossing
can occur here. Because $\psi$ is differentiable, the G\"artner--Ellis theorem gives
Eq.~\eqref{eq:legendre}, and a Legendre--Fenchel transform is convex. Convexity excludes
two separated minima of $I$. Differentiability of $\psi$ at $\bm s=\bm 0$ excludes a flat
minimum, since $I$ vanishes only at the gradients of $\psi$ at $\bm 0$. The minimum is
therefore unique, at $\bm J=\nabla\psi(\bm 0)$.
\hfill$\blacksquare$

The proposition is a standard result of large-deviation theory for finite Markov
processes \cite{Touchette2009,LebowitzSpohn1999}. It rests on three hypotheses. A
\emph{finite state space} and \emph{irreducibility} make the Perron--Frobenius theorem
applicable. \emph{Fixed rates} exclude the contraction over a slow variable treated in
the next subsection.

\paragraph*{Limits of large size.}
The proposition concerns the long-time limit at fixed finite size. A finite system may
have metastable states with different currents and still have a single typical long-time
current, because it switches between them. If the switching time diverges with the system
size, the statistics of the current become singular in the limit of large size. The free
energy behaves in the same way at an equilibrium first-order transition, which is rounded
at any finite size \cite{PrivmanFisher1983,Cardy1988}. When the long-time limit is taken
first, the limiting rate function remains convex. At coexistence, $\psi$ develops a kink
at $\bm s=\bm 0$, and $I$ has a flat minimum over an interval of currents rather than two
separated wells. First-order transitions of this kind occur in chemical reaction
networks, where current fluctuations grow exponentially with the volume at coexistence
\cite{NguyenSeifert2020}. For a one-species autocatalytic network, Smith and Morowitz derived the
corresponding potential in the space of states. It has two wells of equal depth at
coexistence \cite[Sec.~7.6.4]{SmithMorowitz2016}. In the space of time-averaged
currents, the same coexistence produces the flat minimum described above. 
Current fluctuations at a continuous transition have been
characterized in the Schl\"ogl model \cite{RemleinSeifert2024}. The copy-number process
\eqref{eq:cme} has a countable state space, $\mathbb{N}^{n+1}$, so the proposition does
not apply to it directly. Its system size is $\Omega$, and the open ring therefore has
such a limit of large size. Whether it has coexisting states of different current as
$\Omega\to\infty$ is a question about its rate equations \eqref{eq:rateeqs}. It is
addressed in Secs.~\ref{sec:balance} and \ref{sec:flip}.

\paragraph*{Disordered chains.}
The anomalous transport phases of disordered chains were recalled in the Introduction
\cite{DerridaPomeau1982,Sinai1982,BouchaudGeorges1990}. They arise in the limit of large
$n$, which lies outside the finite-state hypothesis. In that limit, the largest barrier
of the random environment dominates transport. The direction of the drift on a random
chain is given by the sign of $\langle\ln(r/o)\rangle$. Around the zero of this average
lies a window of finite width in which the velocity vanishes. A chain driven from one
direction of circulation to the other therefore passes through an extended region of zero
velocity. It does not jump between two branches. A metabolic cycle has a small and fixed
number of intermediates, eight to eleven for an \rTCA-like architecture. The limit of
large $n$ is therefore not relevant here. It becomes relevant only for a long cycle with
quenched heterogeneity across its steps, a distinct problem that we do not pursue.

\paragraph*{Dynamical phase transitions.}
Current large-deviation functions can also become singular away from the typical
current. Bodineau and Derrida showed that a diffusive lattice gas on a ring, conditioned
on an atypical current, passes from time-independent to time-dependent density profiles
\cite{BodineauDerrida2005}. Baek, Kafri and Lecomte derived first- and second-order
transitions in the current distribution of boundary-driven diffusive channels
\cite{BaekKafriLecomte2017}. Related singularities occur for a driven diffusion on a
circle in the limit of low noise \cite{TsobgniNyawoTouchette2016}, and for two-state
models whose rates depend on the history of the trajectory or whose switching time
diverges \cite{Whitelam2018}. Each of these arises in a many-body, hydrodynamic or
low-noise limit, or with rates that are not fixed, and so lies outside one of the
hypotheses of the proposition. Such singularities are reviewed in Ref.~\cite{Jack2020}.

\subsection{Contraction over a slow variable}

The proposition assumes fixed rates. Suppose instead that the rates depend on a slow
variable $h$ that is external to the cycle. In the
open ring it is the concentration of the reductant, which obeys its own balance equation,
the last of Eqs.~\eqref{eq:rateeqs}. We consider the adiabatic case in which $h$ is effectively
frozen while the current is averaged over the time $t$, and we write $U(h)$ for the cost of finding it
at the value $h$, measured on the same scale as the current cost. 
The cost of a time-averaged current $\bm J$ is then the contraction
\begin{equation}
\Phi_{\rm eff}(\bm J)=\min_h\big[\,I(\bm J\mid h)+U(h)\,\big].
\label{eq:contraction}
\end{equation}
We call the rate function of a quantity its cost, since it measures how improbable a
value of that quantity is. The minimization over $h$ is the contraction principle of large-deviation theory
\cite{Touchette2009}. An unlikely current is realized in the least unlikely way, with the
slow variable at the value that makes the total cost smallest.
Equation~\eqref{eq:contraction} is an assumption and is not derived here from the joint
dynamics of the network and the slow variable. Such a derivation would involve histories $h(t)$
and a joint action, and it would have to specify the relative scaling of the observation
time and of the system size associated with the slow variable. It is the adiabatic elimination of 
synergetics \cite{Haken1983}, applied to the
time-averaged current. For a parameter varied slowly along a prescribed protocol, an
adiabatic theorem for the tilted generator has been proved in open quantum dynamics
\cite{Paulino2024}. The scaled cumulant generating function is then the time average of
its instantaneous value. The feedback of the current on the slow variable is not covered
by that result. Within this assumption, a minimum over a family of
convex functions need not be convex, so that the contraction is one mechanism by which two
coexisting currents could arise.

\subsection{The exact conditional rate function}

Consider first a homogeneous ring at a fixed value of the slow variable, in which every step
has the same forward rate $u$ and the same backward rate $v$, so that $r_i=u$ and $o_i=v$
for all $i$. We replace $u$ and $v$ by two combinations. The first is their geometric mean
$\kappa$, called the activity, which sets the speed of the steps. The second is the
affinity $A$ of one step, which measures its bias and vanishes when the two rates are
equal,
\begin{equation}
u = \kappa\,\ee^{A/2},
\qquad
v = \kappa\,\ee^{-A/2},
\qquad
\kappa=\sqrt{uv},
\qquad
A=\ln\frac{u}{v}.
\label{eq:kappaA}
\end{equation}
The cycle affinity is $nA$. The scaled cumulant
generating function of the net number of jumps per unit time is
$\psi(s)=u(\ee^{s}-1)+v(\ee^{-s}-1)$ (see Appendix~\ref{app:identity}), and its Legendre--Fenchel transform is the
rate function
\begin{equation}
I(J\mid u,v)
= J\ln\!\left(\frac{J+\sqrt{J^2+4uv}}{2u}\right)-\sqrt{J^2+4uv}+u+v .
\label{eq:Iexact}
\end{equation}
This result is standard \cite{Touchette2009,LebowitzSpohn1999} and provides the natural
starting point. In this subsection and the next, $J$ denotes the net number of jumps per
unit time, which is $n$ times the current $J_{\rm e}$ through one edge. The rate function
of the edge current is $I(nJ_{\rm e}\mid u,v)$, and the rescaling does not affect the
argument.
Substituting \eqref{eq:kappaA} into \eqref{eq:Iexact} and using
$uv=\kappa^2$, so that the square root is independent of $A$, gives, as shown in Appendix~\ref{app:identity},
\begin{equation}
I(J\mid \kappa, A)
= I_0(J;\kappa)\;-\;\frac{A}{2}\,J\;+\;2\kappa\!\left[\cosh\frac{A}{2}-1\right],
\label{eq:identity}
\end{equation}
where
\begin{equation}
I_0(J;\kappa)= J\operatorname{arcsinh}\frac{J}{2\kappa}-\sqrt{J^2+4\kappa^2}+2\kappa
\label{eq:I0}
\end{equation}
is the unbiased cost. Identity \eqref{eq:identity} is exact for all $J$ and all $A$, and
it underlies the remainder of this section. It shows that the conditional current
cost separates into an unbiased part, a term bilinear in affinity and current, and a term
depending on the affinity alone.

The bilinear term, $-AJ/2$, is always accompanied by the third term,
$2\kappa[\cosh(A/2)-1]\simeq\kappa A^2/4$, the part of the conditional cost that depends
on the affinity alone. In the contraction \eqref{eq:contraction} this term acts as a cost
of displacing the affinity from zero, and it is referred to below as \emph{the response cost}.

\subsection{Curvature of \texorpdfstring{$\Phi_{\rm eff}$}{Phi\_eff} at zero current}
\label{sec:curvaturetheorem}

In a Landau description, a continuous transition to two phases of opposite current
occurs when the curvature of the cost at zero current becomes negative. We therefore
compute that curvature for $\Phi_{\rm eff}$. Let a slow variable $h$ set the affinity
through $A(h)$ and the activity through $\kappa(h)$, and let $U(h)$ be its cost. We assume
that the affinity vanishes at an operating point $h_0$ where $U$ has a stable minimum, so
that $A(h_0)=0$, $U'(h_0)=0$ and $U''(h_0)>0$. The typical current then vanishes at
$h_0$, as it does at the reversal. The contraction is Eq.~\eqref{eq:contraction}, with
the conditional rate function given by the identity \eqref{eq:identity}.

The curvature of $\Phi_{\rm eff}$ at zero current is
\begin{equation}
a\equiv\Phi_{\rm eff}''(0)=\frac{U''}{\kappa_0\left(\kappa_0A'^2+2U''\right)},
\label{eq:theorem}
\end{equation}
where $\kappa_0=\kappa(h_0)$, and $A'=\dd A/\dd h$ and $U''=\dd^2U/\dd h^2$ are evaluated
at $h_0$. Since $U''>0$, the curvature $a$ is positive for every feedback strength $A'$.
The activity feedback $\kappa'(h)$ does not appear.

To derive Eq.~\eqref{eq:theorem}, we insert Eq.~\eqref{eq:identity} into
Eq.~\eqref{eq:contraction} and expand to second order in $J$ and in $\eta=h-h_0$. The
unbiased cost contributes $J^2/(4\kappa_0)$, since $I_0''(0)=1/(2\kappa_0)$. The bilinear
term contributes $-\tfrac{1}{2}A'\eta J$. The response cost contributes
$\tfrac{1}{4}\kappa_0A'^2\eta^2$, and $U$ contributes $\tfrac{1}{2}U''\eta^2$. Activity
feedback enters $I_0$ through $\kappa(h)=\kappa_0+\kappa'\eta$. It multiplies a term
already of order $J^2$ and therefore generates a contribution of order $J^2\eta$. At the
optimum $\eta_*=O(J)$, so this contribution is of order $J^3$ and does not affect the
curvature. Minimizing the quadratic form over $\eta$ gives
\begin{equation}
\eta_*=\frac{A'J/2}{\tfrac{1}{2}\kappa_0A'^2+U''},
\qquad
\Phi_{\rm eff}(J)=\frac{J^2}{4\kappa_0}-\frac{A'^2J^2/4}{\kappa_0A'^2+2U''}+O(J^3),
\end{equation}
so that
\begin{equation}
a=\frac{1}{2\kappa_0}-\frac{A'^2/2}{\kappa_0A'^2+2U''}
=\frac{\kappa_0A'^2+2U''-\kappa_0A'^2}{2\kappa_0\left(\kappa_0A'^2+2U''\right)}
=\frac{U''}{\kappa_0\left(\kappa_0A'^2+2U''\right)} .
\end{equation}
The two terms in $\kappa_0A'^2$ cancel in the numerator, and $A'$ remains only in the
denominator.

A current $J$ becomes less costly if the slow
variable moves away from $h_0$ by an amount $\eta$, because the affinity $A'\eta$ then
biases the ring in the direction of $J$. This lowers the cost by $JA'\eta/2$. The same
displacement raises the cost in two ways, by $U''\eta^2/2$ for the slow variable and by
the response cost $\kappa_0A'^2\eta^2/4$ in the ring. A stronger coupling $A'$ increases
the saving and the response cost together. At the optimal displacement, the net saving is
$J^2A'^2/[4(\kappa_0A'^2+2U'')]$. It remains below the bare cost $J^2/(4\kappa_0)$ for
every $A'$ when $U''>0$. The point $J=0$ therefore remains a local minimum of
$\Phi_{\rm eff}$, whatever the coupling strength. At strong coupling, the net saving
approaches the bare cost, and $a\simeq U''/(\kappa_0A')^2$ tends to zero without changing
sign.

The result is local. It concerns the curvature of $\Phi_{\rm eff}$ at zero current and
does not exclude minima elsewhere, which are examined in Sec.~\ref{sec:scope}. It is also
a statement about the cost \eqref{eq:contraction}, not about the stability of the
deterministic rate equations. The steady states of the rate equations are treated in
Secs.~\ref{sec:balance} and \ref{sec:flip}.

\subsection{Generalization to arbitrary networks}
\label{sec:general}

The cancellation of Sec.~\ref{sec:curvaturetheorem} is a property of rate functions, not
of the ring. For a
network with $d$ independent cycles and $m$ slow variables, the curvature matrix of
$\Phi_{\rm eff}$ at zero current is
\begin{equation}
a=\big(K^{-1}+\bm J_{\rm typ}'\,U''^{-1}\,\bm J_{\rm typ}'^{\top}\big)^{-1},
\label{eq:woodbury}
\end{equation}
where $K$ is the current stiffness matrix, the inverse of the covariance rate of the
currents, $\bm J_{\rm typ}'$ is the $d\times m$ matrix of derivatives of the typical
currents with respect to the slow variables, and $U''$ is the $m\times m$ matrix of second
derivatives of their cost (Appendix~\ref{app:curvmatrix}). The matrix
$a$ is positive definite whenever $U''$ is, for any topology, any number of cycles and any
number of slow variables. Its inverse has a direct interpretation. The inverse of a
stiffness matrix is a covariance matrix \cite{landau1980statistical_ch14}, so $a^{-1}$
describes the fluctuations of the current. Its first term, $K^{-1}$, describes them at
fixed slow variables. The second is the contribution of the fluctuations of the slow
variables, whose covariance is $U''^{-1}$. It is positive semidefinite, so stable slow
variables can only increase the fluctuations of the current and cannot make the curvature
negative. Equation~\eqref{eq:theorem} is the case $d=m=1$. Like that result,
Eq.~\eqref{eq:woodbury} gives the curvature at zero current only.

\subsection{The failure of the Landau construction}

The switch-like reversal reported by Steffens and co-workers \cite{Steffens2021} suggests
a description with two current phases. In Landau form, the cost of the current would be
\begin{equation}
\Phi_{\rm eff}(J)=\Phi_0+\frac{a}{2}J^2+\frac{b}{4}J^4-HJ ,
\label{eq:landau_hope}
\end{equation}
with $a<0$ and $b>0$. The cost then has two minima, at currents of opposite sign, and the
system jumps from one to the other when the bias $H$ changes sign. 
The reversal would then be a first-order transition in $H$, with coexistence at $H=0$,
and the line of coexistence would end at a critical point where $a=0$. At fixed rates this form
is excluded by the proposition of Sec.~\ref{sec:admissible}. 
We now show how a coupling to a slow variable appears to give $a<0$, and why the correct
cost keeps $a>0$.

\begin{figure}[h]
\centering
\includegraphics[width=0.78\textwidth]{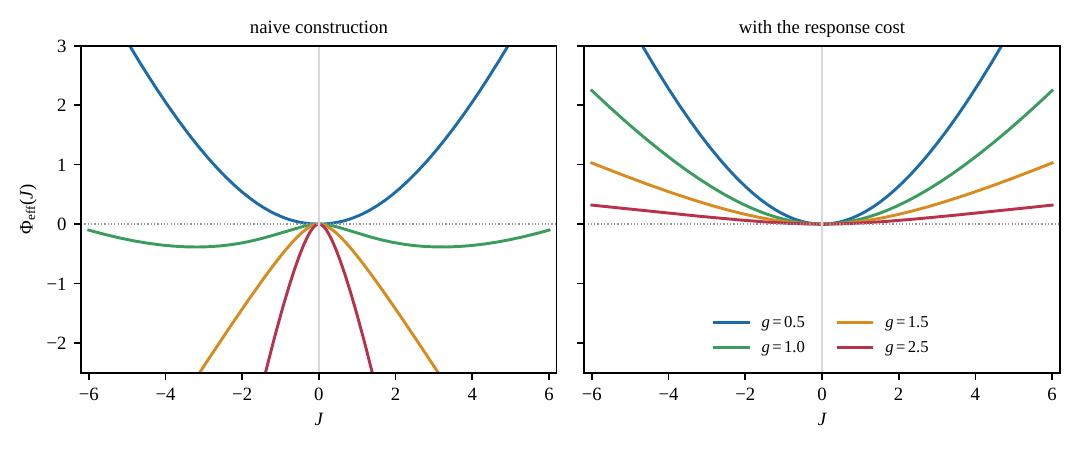}
\caption{Cost $\Phi_{\rm eff}(J)$ of the current after minimization over the slow
variable $h$, for $\kappa=\sigma=\zeta=1$ and the coupling strengths $g$ indicated. Left,
naive construction \eqref{eq:naivephi}, which omits the response cost. At $g=0.5$ the
cost has a single well at $J=0$. At $g=1$ it has two wells at opposite currents, as in
the Landau form \eqref{eq:landau_hope}. At $g=1.5$ and $2.5$ it has a maximum at $J=0$
and decreases without bound. Whenever $a^{\rm naive}<0$, the cost is negative near $J=0$,
which a rate function cannot be. Right, the same minimization with the exact conditional
rate function \eqref{eq:Iexact}, which contains the response cost. The cost is
non-negative, with a single minimum at $J=0$ for every $g$ shown. Its curvature
\eqref{eq:acons} decreases with $g$ but stays positive.}\label{fig:contraction}
\end{figure}

We place the operating point at $h_0=0$ and take the affinity to be linear in $h$,
$A=2gh$, so that the bilinear term of the identity \eqref{eq:identity} is $-gJh$. The cost of the slow variable is taken to be a
Landau polynomial, $U(h)=\tfrac{1}{2}\sigma h^2+\tfrac{1}{4}\zeta h^4$ with $\zeta>0$.
This form is chosen for illustration and is not derived from the dynamics of the
reductant. Only $U''(0)=\sigma$ enters the curvature at zero current, so any cost with
the same curvature at its minimum gives the same result. For $\sigma>0$, $U$ has a single
minimum at $h=0$. The quartic term keeps $U$ bounded below when $\sigma<0$, the unstable
case treated below.
A Landau treatment of two coupled order parameters writes the cost as the sum of their
separate costs and of the lowest-order coupling allowed by symmetry. Reversing the
direction of circulation changes the signs of both $J$ and $A$, so the lowest-order
coupling is bilinear. This gives the naive construction
\begin{equation}
\Phi^{\rm naive}(J,h)=I_0(J)+U(h)-gJh.
\label{eq:naivephi}
\end{equation}
It is minimized over $h$ as in
Eq.~\eqref{eq:contraction}. 
To quadratic order the minimum
is at $h=gJ/\sigma$, and the curvature at $J=0$ is
$a^{\rm naive}=1/(2\kappa)-g^2/\sigma$, which is negative for
$g^2/\sigma>1/(2\kappa)$. This is the hypothesized origin of two current phases. 
Equation~\eqref{eq:identity} shows that \eqref{eq:naivephi} omits the response cost
$2\kappa[\cosh(gh)-1]\simeq\kappa g^2h^2$. This term has the same symmetry and order as $U$. It only changes the coefficient of
$h^2$, so a symmetry argument cannot distinguish it from $U$.
 The naive construction treats that coefficient and $g$ as independent parameters,
whereas the identity ties them together. Restoring the response cost changes the effective stiffness in $h$ from $\sigma$ to
$\sigma+2\kappa g^2$ and gives
\begin{equation}
a=\frac{1}{2\kappa}-\frac{g^2}{2\kappa g^2+\sigma}=\frac{\sigma}{2\kappa(\sigma+2\kappa g^2)}>0,
\label{eq:acons}
\end{equation}
in agreement with \eqref{eq:theorem} for $A'=2g$ and $U''=\sigma$. At $\kappa=\sigma=\zeta=1$ and $g=1$ the naive formula gives
$a^{\rm naive}=\tfrac12-1=-\tfrac12$ and a double well, whereas Eq.~\eqref{eq:acons}
gives $a=\tfrac12-\tfrac13=\tfrac16$ and a single well. Figure~\ref{fig:contraction} shows both landscapes.

\paragraph*{Minima at finite current.}
\label{sec:scope}
Equations~\eqref{eq:theorem} and \eqref{eq:woodbury} give the curvature of
$\Phi_{\rm eff}$ at $\bm J=\bm 0$ only. A positive curvature makes $\bm J=\bm 0$ a local
minimum of $\Phi_{\rm eff}$. It does not exclude further minima at finite current. Two
results constrain such minima. First, we computed $\Phi_{\rm eff}$ away from the origin
for a network with two independent cycles, using the exact rate function and continuous
minimization over $h$ (Appendix~\ref{app:numerics}). 
Along a cut from the origin through one of the candidate minima returned by a grid in
$h$, the cost rises monotonically and has no other minimum.
 Second, the global minimum is unique. If $I(\bm J\mid h)\ge0$ vanishes
only at $\bm J=\bm J_{\rm typ}(h)$ and $U(h)\ge0$ vanishes only at $h_0$, then
$\Phi_{\rm eff}\ge0$ vanishes only at $\bm J=\bm J_{\rm typ}(h_0)$. Any further minimum
would therefore lie at a positive cost and could only be metastable.

\begin{figure}[h]
\centering
\includegraphics[width=0.78\textwidth]{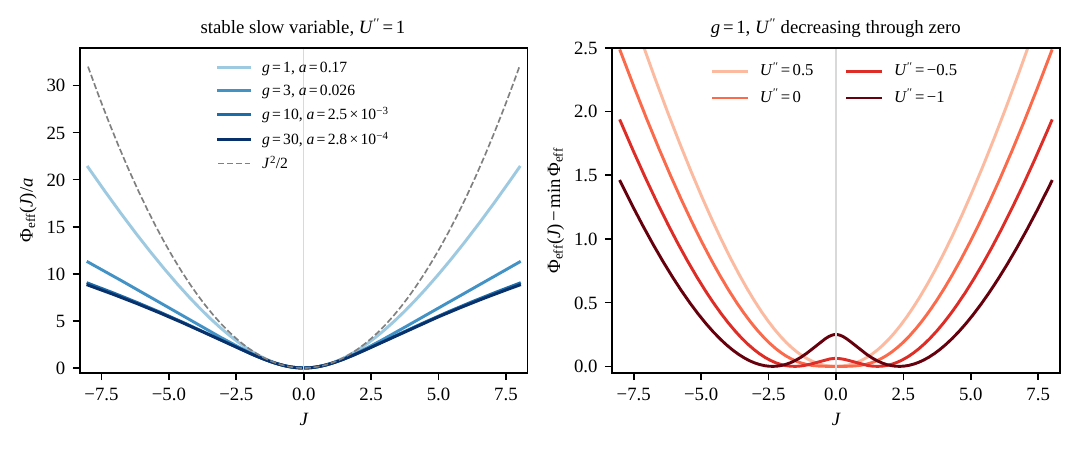}
\caption{Scope of the curvature formula \eqref{eq:theorem}, for the homogeneous ring with
$\kappa=1$, $A=2gh$ and $U(h)=\tfrac12\sigma h^2+\tfrac14h^4$, so that $U''(0)=\sigma$.
Left, a stable slow variable, $U''=1$, for couplings spanning a factor of $30$. Each cost
is divided by its curvature $a$ at $J=0$, given in the legend. Every curve has a single
smooth minimum at $J=0$, where it follows $J^2/2$. As $g$ grows, $a$ decreases and the
shape converges, but the minimum never splits. Right, $g=1$ with $U''$ decreasing through
zero, each curve shifted by its minimum. For $U''<0$ the slow variable is bistable, $J=0$
becomes a local maximum, and two minima appear at opposite currents.}
\label{fig:nogo}
\end{figure}

\paragraph*{An unstable slow variable.}
Equation~\eqref{eq:theorem} was derived for $U''>0$. For $-\kappa_0A'^2/2<U''<0$ it gives
$a<0$. The slow variable is then unstable at $h_0$, and $J=0$ is a local maximum of
$\Phi_{\rm eff}$. In the example of Fig.~\ref{fig:nogo}, a minimum appears at finite
current on each side. For $U''<-\kappa_0A'^2/2$, the stationary point in $h$ is a maximum,
and Eq.~\eqref{eq:theorem} no longer applies. Together with the uniqueness of the global
minimum, these results imply that two current phases require a slow variable with two
stable states, one on each side of $h_0$. The reductant of the open ring relaxes linearly
toward $h_{\rm env}$ and has a single stable state. The reductant in the model of
Ref.~\cite{DynamicalReversal} has two, which arise from the autocatalytic regeneration of
the reduced carrier. The conclusion that the bistability must originate outside the cycle
agrees with Ref.~\cite{Nandan2026}. There, several stationary states require nonlinear
couplings in addition to the autocatalytic core.

\section{Skeleton balance and the direction of the current}
\label{sec:balance}

The results of Sec.~\ref{sec:nogo} concern the cost of current fluctuations. A more
elementary constraint applies directly to the rate equations of the open ring. It follows
from the branching loop-closing step of Sec.~\ref{sec:model}.

\subsection{Skeleton-balance lemma}

\paragraph*{Lemma.}
For the open ring with uniform leak rate $\leak$ and feed $s_Y$,
\begin{equation}
\frac{\dd z}{\dd t} = -J + s_Y-\leak z
\label{eq:zdot}
\end{equation}
at all times, so that at any steady state
\begin{equation}
J = s_Y-\leak\,z
\label{eq:lemma}
\end{equation}
exactly, where $J$ is the closing-step current \eqref{eq:Jdef} and $z$ the pool
\eqref{eq:zdef}. The identity is unchanged by the addition of any number of further
reactions that convert one intermediate into another.

\paragraph*{Proof.}
We sum Eqs.~\eqref{eq:rateeqs} for the $x_i$ and $y$. A reaction contributes to
$\dd z/\dd t$ only through its net change in the number of skeletons, each molecule of an
intermediate counting as one skeleton whatever its number of carbon atoms. Every on-cycle
step \eqref{eq:oncycle} moves one skeleton from one state to another, and its two terms
cancel in the sum. The return step \eqref{eq:anaplerosis} converts one $Y$ into one $X_1$
and cancels in the same way, as does any additional reaction that converts one
intermediate into another. Apart from the feed and the leaks, the loop-closing step
\eqref{eq:closure} is the only reaction that changes the number of skeletons. It adds one
for each net cleavage and contributes $f_c=-J$. The feed and the leaks give the remaining
terms.
\hfill$\blacksquare$

The lemma only counts skeletons. Apart from the uniform leak rate, it uses no property of
the rates. It therefore holds for every value of the parameters, for any ring length and
for any dynamics of the reductant. With nonuniform leak rates, $\leak z$ is replaced by
the total leak flux $\sum_i\leak_ix_i+\leak_Yy$. The lemma is one relation between two
unknowns, the current $J$ and the pool $z$. It does not give the current, because the pool
must still be obtained from the rate equations and depends on all the parameters.

The balance also holds along every trajectory of the stochastic model \eqref{eq:cme}.
Over a time $t$, the change in the number of skeletons is the net number of cleavages,
plus the number of feed events, minus the number of leak events. Along a trajectory, the
time-averaged current $\bar J_t$ and the time-averaged pool $\bar z_t$ therefore satisfy
$\bar J_t-(s_Y-\leak\bar z_t)\to0$ at long times. Coexisting states of different current
would then require coexisting states of different pool, which is the question examined in
the rest of this section and in Sec.~\ref{sec:flip}. A Gillespie simulation confirms the balance within statistical error
(Appendix~\ref{app:numerics}).

The lemma has three consequences for the steady states of the rate equations.

\emph{Steady states without a feed.} Setting $s_Y=0$ in \eqref{eq:lemma} gives
$J=-\leak z\le0$. A leaky cycle with no external source of skeletons can therefore run
only reductively at a steady state with a nonzero pool. It must fix carbon to replace what
it loses. The reductant level and the \COtwo{} activity then set the size of the pool but not the
sign of the current.

\emph{Direction.} Equation~\eqref{eq:lemma} can be written $J=-\leak\,(z-s_Y/\leak)$. At
steady state, the current therefore changes sign when the pool crosses the feed-to-leak
ratio $s_Y/\leak$. It is oxidative below this ratio and reductive above it. The reductant
and \COtwo{} act on the direction only through the pool.

\emph{Coexisting states.} Suppose that the network has two stable steady states at the
same parameters, with pools $z_-<z_+$. By \eqref{eq:lemma}, their currents have opposite
signs if and only if
\begin{equation}
z_-<\frac{s_Y}{\leak}<z_+ .
\label{eq:straddle}
\end{equation}
Bistability is therefore not sufficient for a discontinuous reversal. Two states on the
same side of the feed-to-leak ratio differ in the magnitude of their current, not in its
direction. A discontinuous reversal would also require condition \eqref{eq:straddle}.

Additional reactions that convert one intermediate into another leave the lemma unchanged,
but they can change the steady states, their pools and their stability. The lemma
therefore does not by itself exclude coexisting states of opposite direction in a larger
network. It shows only that such states would have to satisfy \eqref{eq:straddle}.
\paragraph*{Partial branching.}
\label{sec:dial}
A change in the branching step itself alters the balance. Suppose that only a fraction
$\alpha$ of the cleavage events release $Y$, and that in the remainder this skeleton is
removed from the system irreversibly. The forward loop-closing step then divides into
$X_n\to X_1+Y$ at rate $\alpha k_c$ and $X_n\to X_1$ at rate $(1-\alpha)k_c$. The reverse
condensation $X_1+Y\to X_n$ still consumes one $Y$. For this modified ring,
Eq.~\eqref{eq:zdot} becomes
\begin{equation}
\frac{\dd z}{\dd t}=-J-(1-\alpha)k_cx_n+s_Y-\leak z .
\label{eq:dial}
\end{equation}
The term in $1-\alpha$ acts as an additional loss. At steady state, the current changes
sign where the total loss $\leak z+(1-\alpha)k_cx_n$ equals the feed. The reversal is
then no longer fixed by the pool alone. At $\alpha=0$, a reductive turn adds no skeleton,
and the cycle is catalytic rather than autocatalytic. The growth rate $\Lam$ of
Sec.~\ref{sec:growth} vanishes at $\alpha=0$ and increases with $\alpha$.

\subsection{Uniqueness of the steady state at fixed reductant}
\label{sec:unique}

Condition \eqref{eq:straddle} presupposes two steady states. We now show that, at fixed
reductant level $h$ and \COtwo{} activity $c$, the open ring has only one steady state.

\paragraph*{Proposition.}
Let $h$ and $c$ be fixed, let all rate constants be positive, and let the leak rates
$\leak_i$ and $\leak_Y$ be non-negative. For any feed $s_Y>0$, the rate equations
\eqref{eq:rateeqs} for the $x_i$ and $y$ have exactly one steady state with positive
concentrations. Without a feed, $s_Y=0$, they have at most one.

\paragraph*{Proof.}
Write $w=o_cx_1y$ for the flux of the reverse condensation. Apart from $w$, the
steady-state equations are linear. A skeleton that enters the interior of the ring,
$X_2,\dots,X_n$, moves along it until it is cleaved at $X_n$, returns to $X_1$ through the
reverse of the first step, or leaks. Let $\rho_c$, $\rho_b$ and $\rho_\ell$ be the
probabilities of these three outcomes for a skeleton that enters at $X_2$, and $\pi_c$,
$\pi_b$ and $\pi_\ell$ those for a skeleton that enters at $X_n$, each set summing to one.
At steady state the interior receives the flux $r_1x_1$ at $X_2$ and the flux $w$ at
$X_n$, so that
\begin{equation}
k_cx_n=\rho_c\,r_1x_1+\pi_c\,w,
\qquad
o_1x_2=\rho_b\,r_1x_1+\pi_b\,w .
\label{eq:interior}
\end{equation}
Substituting \eqref{eq:interior} into the equations for $x_1$ and $y$ gives
\begin{equation}
k_a\,y=\beta\,x_1+\pi_\ell\,w,
\qquad
\nu\,w=\mu\,x_1+s_Y ,
\label{eq:reduced}
\end{equation}
with
\begin{equation}
\beta=k_{ar}+\leak_1+\rho_\ell\,r_1,
\qquad
\nu=\Big(1+\frac{\leak_Y}{k_a}\Big)\pi_\ell+1-\pi_c,
\qquad
\mu=\rho_c\,r_1+k_{ar}-\Big(1+\frac{\leak_Y}{k_a}\Big)\beta ,
\end{equation}
where $\beta>0$ and $\nu>0$. Eliminating $y$ from $w=o_cx_1y$ with the first of
Eqs.~\eqref{eq:reduced} gives $w=o_c\beta x_1^2/(k_a-o_c\pi_\ell x_1)$, which is positive
only for $x_1<k_a/(o_c\pi_\ell)$. The steady states with positive concentrations are
therefore the roots of
\begin{equation}
\Gamma(x_1)=\frac{o_c\,\beta\,x_1^2}{k_a-o_c\pi_\ell\,x_1}-\frac{\mu\,x_1+s_Y}{\nu}
\label{eq:Gamma}
\end{equation}
in the interval $0<x_1<k_a/(o_c\pi_\ell)$. The first term is convex and increasing. It
vanishes with zero slope at $x_1=0$ and is unbounded on the interval. The second term is
linear, so $\Gamma$ is strictly convex and tends to $+\infty$ at the upper end of the
interval. For $s_Y>0$, $\Gamma(0)=-s_Y/\nu<0$, and $\Gamma$ has exactly one root. For
$s_Y=0$, $\Gamma(0)=0$, and strict convexity allows at most one further root. At a root,
$w>0$, and the first of Eqs.~\eqref{eq:reduced} gives $y>0$. At steady state, the
interior concentrations $x_2,\dots,x_n$ obey linear equations whose only inputs are the
positive inflows $r_1x_1$ at $X_2$ and $w$ at $X_n$. They are therefore positive.
\hfill$\blacksquare$

The proposition establishes uniqueness but not stability. In every computation reported
here, the steady state is linearly stable.

At fixed reductant the ring chemistry therefore cannot be bistable, for any rate constants
and any distribution of leak rates. Coexisting steady states of the full model can arise
only through the reductant. They are the roots in $h$ of the reductant balance
\begin{equation}
F-\gamma h=R(h),
\qquad
R(h)=\sum_{i\in S_R}f_i+f_a ,
\label{eq:hbalance}
\end{equation}
in which the consumption $R$ is evaluated at the unique steady state of the ring at that
$h$.

The proposition agrees with a theorem of Nandan, Nghe and Unterberger, according to which
an autocatalytic core in which every species is degraded, and which receives no inflow,
has at most one nonzero stationary state \cite{Nandan2026}. For the present ring, the
proposition contains the analogous statement and extends it to a ring with a feed.

\section{Absence of hysteresis in the full model}
\label{sec:flip}

Section~\ref{sec:balance} shows that the ring has a single steady state when the reductant
level is held fixed. In the full model the reductant level is not fixed. It is determined
by the balance \eqref{eq:hbalance}, which could have several roots. How many roots does the reductant balance have? With several steady
states of opposite current, the reversal would be discontinuous and would show hysteresis.
With a single steady state, it is a crossover. We compute the steady states, first along sweeps of the \COtwo{} activity and then for
parameters drawn over wide ranges.

\begin{figure}[h!]
\centering
\includegraphics[width=0.75\textwidth]{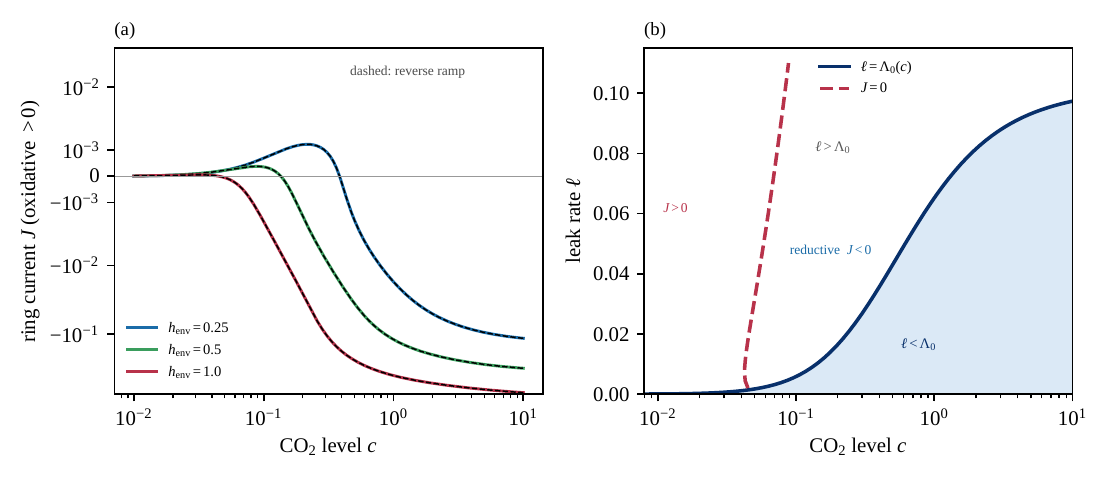}
\caption{Reversal of the current with \COtwo{} activity. 
(a) Ring current against \COtwo{} activity for three environmental reductant levels. The
vertical axis is scaled as $\operatorname{arcsinh}(J/10^{-3})$, which is linear for
$|J|\ll10^{-3}$ and logarithmic in $|J|$ for $|J|\gg10^{-3}$, so that both signs of the
current can be shown. The ramp-up (solid) and ramp-down (dashed) branches are
indistinguishable.
(b) The two loci in the plane of \COtwo{} activity and leak rate, for
$h_{\rm env}=1.0$ and $s_Y=0.02$.}
\label{fig:flip}
\end{figure}

We increase and then decrease the \COtwo{} activity at fixed leak rate $\leak=0.02$ and
feed $s_Y=0.02$. At every point, we integrate the rate equations \eqref{eq:rateeqs} to
their steady state. Figure~\ref{fig:flip} shows the result for three values of the
environmental reductant level, $h_{\rm env}=0.25$, $0.5$ and $1.0$. The current passes
smoothly through zero at $c=0.385$, $0.136$ and $0.0455$, respectively. The ramp-up and
ramp-down branches coincide to machine precision. There is no hysteresis and no
discontinuity along these sweeps. The leak rate, the feed and all other parameters are
varied below.

We repeated these tests with all ten parameters drawn log-uniformly over wide ranges,
given in Appendix~\ref{app:numerics}. The ranges include slow relaxation of the
reductant, the regime in which the consumption of reductant by the cycle feeds back most
strongly on its level. Ramps of the \COtwo{} activity in both directions show no
hysteresis, including for parameter sets in which the current reverses within the ramp.
Searches from many initial states find a single steady state at every point, always
linearly stable, for currents of either sign.

These searches cover only the ranges sampled, and a search from many initial states can
miss states with small basins of attraction. The proposition of Sec.~\ref{sec:unique}
reduces the search to a single variable, because the steady states of the full model are
the roots in $h$ of Eq.~\eqref{eq:hbalance}. For $1000$ parameter sets drawn over the
same ranges, $F-\gamma h-R(h)$ changes sign exactly once on a fine logarithmic grid in
$h$. Each of these models therefore has a single steady state, up to pairs of roots closer
than the grid spacing. Uniqueness for all parameter values would follow from the
monotonicity of $\gamma h+R(h)$, which is not proved here.

Figure~\ref{fig:flip}(b) shows the loci $\leak=\Lam(c)$ and $J=0$ in the plane of
\COtwo{} activity and leak rate. Below the line $\leak=\Lam(c)$, the cycle grows faster
than it leaks. The locus $J=0$ is a crossover line, across which nothing is singular. It
lies above $\leak=\Lam(c)$ except at the smallest leak rates, because the reversal occurs
at low \COtwo{}, where $\Lam$ is small.
The two loci cross at $\leak\simeq1.4\times10^{-3}$.

The leak rate enters the direction rule directly. By Eq.~\eqref{eq:lemma}, the current
changes sign where the pool reaches $s_Y/\leak$, so every other parameter acts on the
direction only by moving the pool relative to that value. The effect of leakage on the
location of the reversal is nonetheless modest, because the pool $z$ decreases as $\leak$
grows and partly offsets the change in $s_Y/\leak$. When the \COtwo{} activity is scanned
at $h_{\rm env}=1.0$ and leak rates from $0.002$ to $0.15$, the current changes sign at
every leak rate, and the reversal point $c_{\rm flip}$ varies only between $0.042$ and
$0.111$.

We rank the parameters by the shift they produce in the reversal point, at the leak rate
and feed of Fig.~\ref{fig:flip}(a) and $h_{\rm env}=1.0$. For each parameter $p$, we
compute the logarithmic sensitivity $\partial\ln c_{\rm flip}/\partial\ln p$. It is
$+1.74$ for the reversibility $q$ of the on-cycle steps, $-1.60$ for the environmental
reductant level $h_{\rm env}$ and $-0.62$ for the on-cycle rate $k$. It is $+0.50$ for the
feed $s_Y$ and for the condensation rate $o_c$, and $-0.50$ for the cleavage rate $k_c$,
so that near the reference values the closing step acts only through the ratio
$o_c/k_c$. It is $+0.16$ for the leak rate $\leak$, $-0.04$ for the return rate $k_a^0$,
and below $0.01$ in magnitude for $k_{ar}$ and $\gamma$. The leak rate and the feed fix
the pool $s_Y/\leak$ at which the current changes sign. The \COtwo{} activity at which the
pool reaches that value depends mainly on $q$ and $h_{\rm env}$.

\begin{figure*}[t]
\centering
\includegraphics[width=0.75\textwidth]{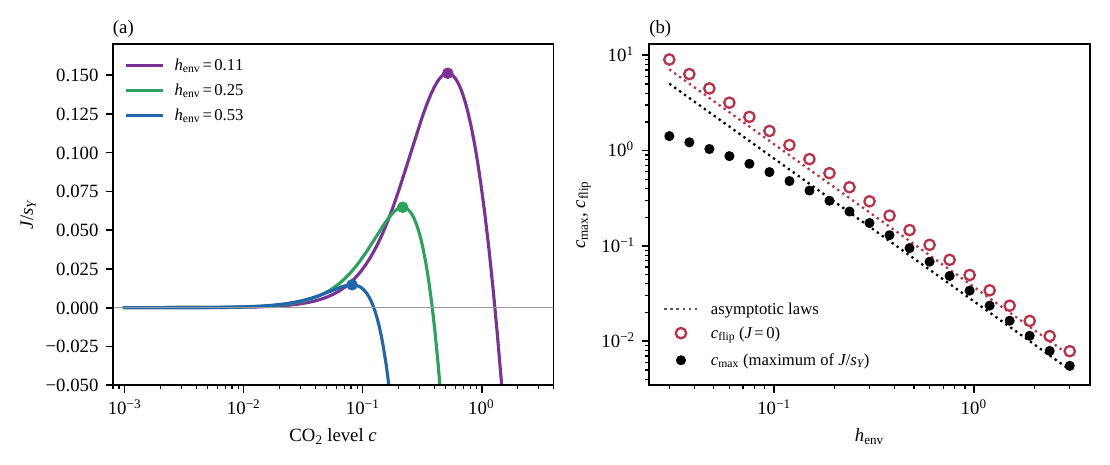}
\caption{The oxidative maximum. (a)~Current $J$, in units of the feed $s_Y$, against
the \COtwo{} level $c$ for three values of $h_{\rm env}$. The current passes through a
maximum (dots) before changing sign at $c_{\rm flip}$, and it vanishes at low $c$, where
the return step no longer replenishes the ring. (b)~Computed values of $c_{\rm flip}$
and $c_{\rm max}$ against $h_{\rm env}$. The dotted lines are the asymptotic laws, 
Eq.~\eqref{scalinglaw} with the prefactor of
Appendix~\ref{app:scaling}, and $c_{\rm max}=c_{\rm flip}/\sqrt2$. Parameters as in
Fig.~\ref{fig:flip}(a).}
\label{fig:peak}
\end{figure*}

\paragraph*{The oxidative current has a maximum.}
On the oxidative side of the reversal, $J$ does not grow monotonically as $c$ decreases.
It passes through a maximum and returns to zero as $c\to0$ [Fig.~\ref{fig:peak}(a)]. An
oxidative ring loses its intermediates by leakage, and the return step $Y\to X_1$ must
replenish them. Its rate constant $k_a=k_a^0hc^2$ vanishes with the \COtwo{} level. At
low $c$, the feed therefore remains in $Y$, the ring empties, and $J\to0^{+}$. An
oxidative current thus requires enough \COtwo{} to replenish the ring, and little enough
that the carboxylation steps run as decarboxylations. The maximum lies between these two
limits. By Eq.~\eqref{eq:lemma}, it is also the minimum of the pool $z$. The ring then
oxidizes the largest fraction of its feed, and the height of the maximum is bounded by
$s_Y$.

We call $c_{\rm max}$ the \COtwo{} level at which $J/s_Y$ is maximal. It is smaller than
$c_{\rm flip}$ for every $h_{\rm env}$ [Fig.~\ref{fig:peak}(b)]. 
At large $h_{\rm env}$, the ratio $c_{\rm flip}/c_{\rm max}$ tends to $\sqrt2$, as shown
below, so the oxidative current is largest close to the reversal. 
As $h_{\rm env}$ decreases, the reversal moves to larger $c$, where the
return step is faster. The height of the maximum then increases from order $10^{-4}\,s_Y$ at $h_{\rm env}=3$ to
$0.24\,s_Y$ at $h_{\rm env}=0.03$. In the
oxidative \TCA{} cycle, the same requirement is met by pyruvate carboxylase. It
replenishes oxaloacetate from pyruvate and bicarbonate and compensates for the
intermediates withdrawn for biosynthesis \cite{Owen2002}.

At large $h_{\rm env}$, $c_{\rm max}$ and $c_{\rm flip}$ both scale like
$h_{\rm env}^{-3/2}$ [Fig.~\ref{fig:peak}(b)]. A simple argument gives this exponent for
$c_{\rm flip}$. At $J=0$ the loop-closing step is balanced, $k_cx_n=o_cx_1y$, so that the
ratio $G=x_n/x_1$ obeys $G=(o_c/k_c)\,y$. At large $h_{\rm env}$, the reversal occurs at
small $c$, where the return step, with $k_a\propto hc^2$, is slow. Almost all the
skeletons are then in $Y$, and the lemma gives $y\simeq s_Y/\leak$. The reversal
therefore occurs when $G\simeq o_cs_Y/(k_c\leak)$. The consumption of reductant is also
small, so that $h\simeq h_{\rm env}$.

By Eq.~\eqref{eq:rates}, the forward rate of a step contains a factor $h$ if the step
consumes reductant and a factor $c$ if it fixes \COtwo{}, while the reverse rate is
constant. If every step from $X_1$ to $X_n$ were at equilibrium, $G$ would be the product
of the ratios $r_i/o_i$. With reduction on steps $1$, $3$, $5$ and $6$ and carboxylation
on steps $5$ and $6$, this gives $G\propto h\cdot h\cdot hc\cdot hc=h^4c^2$, and a fixed
$G$ would give $c_{\rm flip}\propto h_{\rm env}^{-2}$. Leakage removes one of the four
factors. At equilibrium, the pool $X_4$, $X_5$ beyond the third step would grow in
proportion to $h$, and so would its leak. The flux into this pool must pass through the
second step, whose rate does not depend on $h$. The second step therefore becomes a
bottleneck. The pool is set by the balance between the flux through the second step and
the leak, and the factor $h$ of the third step drops out. Then $G\propto h^3c^2/\leak$.
When $G$ is set equal to $o_cs_Y/(k_c\leak)$, the factor $1/\leak$ cancels, and
\begin{equation}
c_{\rm flip}\propto\Big(\frac{o_cs_Y}{k_ck}\Big)^{1/2}h_{\rm env}^{-3/2}.
\label{scalinglaw}
\end{equation}
The leak rate enters only through corrections in $\leak/q$ and $\leak/q^2$, which give
$c_{\rm flip}$ a weak dependence on $\leak$. The asymptotic law, with the exact
prefactor, is derived in Appendix~\ref{app:scaling}.

We can use the same argument to compute $c_{\rm max}$. The current can be written exactly as
$J=x_1(o_cy-k_cG)$. At large $h_{\rm env}$, $y\simeq s_Y/\leak$ and $G\propto c^2$, so
the second factor decreases linearly in $c^2$ and vanishes at $c_{\rm flip}$. The ring is
filled by the return step, whose rate $k_a=k_a^0hc^2$ contains $c^2$, while the escape
from $X_1$ does not depend on $c$. Hence $x_1\propto c^2$, and
\begin{equation}
J\propto c^2\big(c_{\rm flip}^2-c^2\big),
\label{eq:peakshape}
\end{equation}
which is maximal at $c_{\rm max}=c_{\rm flip}/\sqrt2$. The ratio is fixed by the
stoichiometry, two molecules of \COtwo{} in the return step and two on the ring, and not
by the rate constants. Both loci therefore follow the law \eqref{scalinglaw}, and the
height of the maximum, proportional to $c_{\rm max}^2$, decreases as $h_{\rm env}^{-3}$.
For $h_{\rm env}\ge10^3$, Eq.~\eqref{eq:peakshape} reproduces the computed current to
within $1\%$.
The exponents $-3/2$ and $-3$ and the ratio $1/\sqrt2$ are the values, for the present
ring, of general rules that depend on which steps consume reductant or fix \COtwo{}.
These rules extend to rings with other numbers of carboxylations and will be presented
elsewhere.

At lower $h_{\rm env}$, the reversal moves to large $c$, where the return step is fast
and $x_1$ no longer grows as $c^2$. The maximum then separates from the reversal and is set
mainly by the return rate. Multiplying $k_a^0$ by $4$ halves $c_{\rm max}$ in this regime.
Because $k_a$ contains a single factor $h$, $c_{\rm max}$ varies more slowly than
$c_{\rm flip}$, with a local slope of $-0.66$ at $h_{\rm env}=0.03$.

\paragraph*{The steps of the ring reverse in sequence.}
The current $J$ is measured on the loop-closing step. The net flux on the on-cycle step
$X_i\to X_{i+1}$ is $f_i=r_ix_i-o_ix_{i+1}$, counted positive in the reductive sense, as
in Sec.~\ref{sec:model}. Without leaks, every on-cycle step would have the net flux
$f_i=-J$. Leakage makes the fluxes differ from step to step. Consider the arc of the ring
formed by $X_{i+1},\dots,X_n$. At steady state, the flux $f_i$ that enters the arc equals
the reductive flux $-J$ that leaves it through the loop-closing step, plus the total leak
from the arc,
\begin{equation}
f_i+J=\sum_{j=i+1}^{n}\leak_j\,x_j ,
\qquad i=1,\dots,n-1.
\label{eq:arc}
\end{equation}
This follows from summing the rate equations of $X_{i+1},\dots,X_n$, in which the fluxes
of the steps inside the arc cancel. It is the skeleton count of the lemma
\eqref{eq:lemma}, applied to an arc of the ring rather than to the whole network. It
holds exactly at any steady state, for any distribution of leak rates.

Subtracting Eq.~\eqref{eq:arc} for step $i+1$ from that for step $i$ gives
$f_i-f_{i+1}=\leak_{i+1}x_{i+1}\ge0$, and for the last step $f_{n-1}+J=\leak_nx_n\ge0$.
The net fluxes therefore decrease around the ring in the reductive direction,
$f_1\ge f_2\ge\dots\ge f_{n-1}\ge -J$. A negative $J$ thus implies that every step runs
reductively, including the two carboxylations, so that a reductive loop-closing step means
carbon fixation by the whole ring. A positive $J$, however, does not imply that every step
runs oxidatively. It guarantees only that the loop-closing step does. Step $i$ reverses
once $J$ exceeds the leak flux $\sum_{j>i}\leak_jx_j$ from the arc beyond it. The
oxidative steps therefore form a contiguous block that ends at the loop-closing step. As
the conditions change, this block can only grow one step at a time, so the steps reverse
in sequence, starting next to the loop-closing step. Between the reversal of the
loop-closing step and that of the whole ring, there is a range of conditions in which the
ring runs in both directions at once. The flux that leaves $X_1$, which the return step
replenishes from $Y$, then divides. One part runs reductively along the low-index steps,
and the other runs oxidatively through the loop-closing step. Both reach the intermediate
at which the sign changes, which loses material only by leakage. In the \rTCA{} cycle,
this corresponds to a reductive branch from oxaloacetate and an oxidative branch through
citrate. A branched configuration of this kind occurs in many bacteria whose genomes lack part of
the cycle \cite{Huynen1999}. In the model, it arises with every step present, from
leakage alone.
The same configuration has been proposed for a green sulfur bacterium grown with acetate,
in which the reductive branch from oxaloacetate and the oxidative branch through citrate
would meet at $\alpha$-ketoglutarate \cite{Tang2010}. Because the oxidative steps form a
block that ends at the loop-closing step, such a branch requires the net formation of
citrate from acetyl-CoA and oxaloacetate. Citrate synthase activity was not detected in
these cells \cite{Tang2010}, and a flux analysis by the same group assigned net reductive
flux to every step of the cycle \cite{Feng2010}.

To follow the sequence of reversals, we computed the flux on every step along the sweeps
of Fig.~\ref{fig:flip}(a). The ring has $n=8$ intermediates and therefore eight steps, the
seven on-cycle steps $X_i\to X_{i+1}$, numbered $i=1,\dots,7$, and the loop-closing step.
For $h_{\rm env}=1.0$, the loop-closing step reverses at $c=0.0455$. As $c$ decreases
further, steps $7$, $6$ and $5$ reverse in that order, the last at $c=0.024$. 
Steps $1$ to $4$ remain reductive down to $c=10^{-2}$, which is the end of the sweep. The other two sweeps show
the same order. On the side of the crossover where $J>0$, the ring is thus a branched
cycle, partly reductive and partly oxidative, and not a fully oxidative one.

By Eq.~\eqref{eq:arc}, step $i$ reverses only when $J$ exceeds the leak flux from the arc
beyond it. The balance of $X_1$ adds that the return step replaces exactly what the ring
loses, $f_a=\sum_{j=1}^{n}\leak_jx_j$, as anaplerosis balances cataplerosis in the
\TCA{} cycle \cite{Owen2002}. The whole ring therefore runs oxidatively only if
\begin{equation}
J>f_a-\leak_1x_1 ,
\label{eq:fullox}
\end{equation}
that is, if the cycle current exceeds the withdrawal of skeletons from
$X_2,\dots,X_n$. Both sides are fluxes that isotope tracing can measure. With further
anaplerotic inputs along the ring, the right-hand side becomes the net withdrawal. An
oxidative cycle whose net withdrawal exceeds its current is therefore necessarily
branched. In the model at the reference leak rate, $\leak=0.02$, and at
$h_{\rm env}=1$, the withdrawal exceeds $J$ throughout the sweep, and steps $1$ to $4$
never reverse. It falls below $J$ when the reductant is about ten times scarcer, for
$h_{\rm env}<0.09$, or when the leak rate is ten times smaller. The branched regime does
not disappear as $\leak\to0$ at fixed feed. The pool then grows as $1/\leak$, and the
withdrawal remains comparable to the feed. All steps have the same flux $-J$ only in a
closed ring, without feed or leak. Each step reverses smoothly and without hysteresis,
as $J$ does.

Finally, reductive and oxidative fluxes in different parts of the cycle were also found
in the kinetic model of Ref.~\cite{Sumi2021}, with an external source of acetyl-CoA.
Simultaneous synthesis and breakdown of the cycle intermediates has also been observed in
a non-enzymatic network promoted by ferrous iron \cite{Muchowska2019}. In mammalian cells
under hypoxia or with defective mitochondria, $\alpha$-ketoglutarate derived from
glutamine is carboxylated reductively to citrate, while the remainder of the cycle
continues to operate oxidatively \cite{Wise2011,Metallo2012,Mullen2012}. Glutamine enters
the ring at $\alpha$-ketoglutarate. With this input counted against the withdrawal,
Eq.~\eqref{eq:arc} allows the steps on either side of the input to run in opposite
directions. The two branches then diverge from $\alpha$-ketoglutarate, whereas in the ring
without such an input they converge on a single intermediate. Reductive carboxylation in
these cells increases with the $\alpha$-ketoglutarate to citrate ratio \cite{Fendt2013}.
If the cycle in these cells, like the ring, has a single steady state at fixed conditions,
the fraction of citrate produced reductively should depend only on the oxygen level and
not on its history. Lowering the oxygen level slowly and then restoring it would trace the
same curve. A hysteresis in this fraction would point to a slow variable outside the
cycle, such as the expression of its enzymes or the redox state of the NAD(P) pools.

\section{Conclusions}
\label{sec:conclusions}

The Krebs cycle can run forward, oxidizing carbon, or in reverse, fixing \COtwo{}, and
experiments show that elevated \COtwo{} can switch it from one direction to the other. We
asked whether this switch is a phase transition, in which the two directions coexist and
the cycle jumps between them with hysteresis, or a smooth crossover, in which the net flux
passes continuously through zero. To answer it, we studied a ring of eight intermediates
closed by citrate cleavage, a step that produces two carbon skeletons from one and makes
the cycle autocatalytic. Every intermediate is lost from the cycle at a leak rate
$\leak$, organic carbon enters at a feed rate $s_Y$, and a reductant at level $h$ and
\COtwo{} at activity $c$ drive the reducing and carboxylating steps. The direction of the
cycle is measured by the net current $J$ through the citrate-cleavage step, positive when
the cycle runs oxidatively. In this model, over all the parameter ranges examined, the
reversal is a smooth crossover.

This main conclusion is supported by four results. First, in a finite system whose rates are fixed,
the probability of observing a given current averaged over a long time has a single
maximum, so that the two directions cannot coexist (Sec.~\ref{sec:admissible}).
Coexistence could appear only in the limit of a very large system, or if the rates
themselves vary. Second, the rates vary if they depend on a slowly changing quantity such
as the reductant level. Such a quantity cannot by itself create two coexisting directions
as long as it has a single stable value, however strongly it changes the bias of the
cycle (Secs.~\ref{sec:curvaturetheorem} and \ref{sec:scope}). It can do so only if it is
itself bistable, which is the mechanism of our earlier model of the reversal
\cite{DynamicalReversal}. Third, counting carbon skeletons gives an exact relation between
the current and the total amount of material in the cycle, the pool $z$. At steady state
$J=s_Y-\leak z$, so that the cycle runs reductively when the pool exceeds the ratio
$s_Y/\leak$ of feed to leak rate, and oxidatively when it is below it
(Sec.~\ref{sec:balance}). Fourth, at a fixed reductant level and with a nonzero feed, the
ring has exactly one steady state, for any values of the rate constants. When the
reductant level is allowed to adjust, a count of the steady states for $1000$ random
parameter sets found exactly one in every case, and ramping \COtwo{} up and down gave no
hysteresis (Sec.~\ref{sec:flip}).

Because material leaks out at every intermediate, the flux changes from step to step
around the ring. The citrate-cleavage step reverses first, and the other steps follow one
at a time as \COtwo{} decreases. Over a range of conditions, part of the ring runs
reductively and part oxidatively, with two branches that converge on a single
intermediate. This branched configuration occurs in many bacteria whose genomes lack part
of the cycle \cite{Huynen1999}. In the ring it arises from leakage alone, with every step
present. The whole ring runs oxidatively only when the cycle current exceeds the
withdrawal of skeletons from the intermediates other than oxaloacetate, a condition
stated entirely in measurable fluxes.

On the oxidative side, the current passes through a maximum and vanishes at low \COtwo{},
because the ring can only be replenished by a step that consumes \COtwo{}. At large
reductant levels, the \COtwo{} activity at the reversal follows
$c_{\rm flip}\propto(o_cs_Y/k_ck)^{1/2}h_{\rm env}^{-3/2}$, where $k_c$ and $o_c$ are the
rates of citrate cleavage and condensation, $k$ is the on-cycle rate and $h_{\rm env}$ is
the reductant level imposed by the environment. It depends only weakly on the leak rate.
The maximum of the oxidative current lies at $c_{\rm flip}/\sqrt2$, a ratio fixed by the
stoichiometry of the carboxylations and independent of the rate constants.

Experimentally, ramping \COtwo{} or reductant up and down across the reversal point should
give superimposable branches, and relaxation after a perturbation should show no critical
slowing down as the current passes through zero. Hysteresis that disappears when the
reductant is clamped would indicate a bistable reductant, as in
Ref.~\cite{DynamicalReversal}. Hysteresis that persists on clamping would not be accounted
for by the present model. To our knowledge, the switch-like response of
Ref.~\cite{Steffens2021} has not been recorded as an up-and-down ramp. Repeating it as one,
with each step held long enough for enzyme levels to reach steady state, is the direct
test of the model. The non-enzymatic networks of Muchowska and co-workers
\cite{Muchowska2017,Muchowska2019}, operated with a continuous feed, would allow a second
test. At high reductant, the \COtwo{} activity at the reversal should scale as the square
root of the feed rate and depend only weakly on the dilution rate, and the oxidative
current should peak at a \COtwo{} activity $\sqrt2$ times lower. Isotope tracing that
resolves the direction of individual steps should find, near the reversal, a ring that
runs in both directions at once, and a fully oxidative ring only where the citrate
synthase flux exceeds the net withdrawal from the other intermediates.

The first two results do not depend on the number of intermediates or on the topology of
the network, and they apply to other metabolic cycles. The relation $J=s_Y-\leak z$
requires that citrate cleavage be the only step that changes the number of skeletons. It
would have to be rederived for the other autocatalytic carbon-fixation cycles, such as the
Calvin--Benson cycle \cite{Barenholz2017} and the cycles of archaea \cite{Berg2010}. The model has two
limitations that remain to be considered. The first is that uniqueness of the steady state is proved only at
fixed reductant. When the reductant level adjusts, each steady state is a level at which
the net input of reductant equals its consumption by the cycle. We found exactly one such
level in each of the $1000$ parameter sets examined, but we have not proved that there is
always only one. The second is that carbon enters the ring at a single point. In mammalian
cells it also enters elsewhere, for instance as glutamine at $\alpha$-ketoglutarate. The
skeleton balance then holds with the total input in place of $s_Y$, but the branches can
diverge from each input, as in hypoxic cells that carboxylate $\alpha$-ketoglutarate
reductively while the rest of the cycle runs oxidatively
\cite{Wise2011,Metallo2012,Mullen2012}.

The reversal of the cycle is therefore not a phase transition in this model. It is a
smooth crossover, which occurs when the pool passes through the ratio of feed to leak
rate. Whether the same system undergoes a genuine phase transition, with an order
parameter other than the current, is a question we treat in a separate paper.

\begin{acknowledgments}
S.C. thanks Yves Pomeau for drawing his attention to the role of spatial effects, which
led to the discussion of Sec.~\ref{sec:wellmixed}. S.C. also thanks the Japan Society for
the Promotion of Science (JSPS) for financial support through a JSPS Invitational
Fellowship for Research in Japan (Fellowship ID L17534).
\end{acknowledgments}

\appendix

\section{The rate function of a homogeneous ring and the identity
\texorpdfstring{\eqref{eq:identity}}{(I)}}
\label{app:identity}

Consider a homogeneous ring of $n$ sites with forward rate $u$ and backward rate $v$ on
every edge, at a fixed value of the slow variable. Let $Q_t$ be the number of forward
steps minus the number of backward steps up to time $t$. Because the ring is homogeneous,
the total exit rate $u+v$ is the same at every site. The times at which jumps occur
therefore form a Poisson process of rate $u+v$ that is independent of the position on the
ring. Each jump is forward with probability $u/(u+v)$ and backward otherwise,
independently of all the others. Splitting a Poisson process in this way gives two
independent Poisson processes. The number of forward jumps $N_+$ and the number of
backward jumps $N_-$ in a time $t$ are therefore independent Poisson variables with means
$ut$ and $vt$.

For a Poisson variable $N$ with mean $\lambda t$,
\begin{equation}
\avg{\ee^{sN}}
=\sum_{m=0}^{\infty}\ee^{sm}\,\ee^{-\lambda t}\frac{(\lambda t)^m}{m!}
=\ee^{-\lambda t}\sum_{m=0}^{\infty}\frac{(\lambda t\,\ee^{s})^m}{m!}
=\ee^{\lambda t(\ee^{s}-1)} .
\label{eq:poissonmgf}
\end{equation}
Since $Q_t=N_+-N_-$ and the two counts are independent,
\begin{equation}
\avg{\ee^{sQ_t}}=\avg{\ee^{sN_+}}\avg{\ee^{-sN_-}}
=\ee^{ut(\ee^{s}-1)}\,\ee^{vt(\ee^{-s}-1)} .
\end{equation}
Taking the logarithm and dividing by $t$ gives the limit in Eq.~\eqref{eq:scgf_def}, which
is reached exactly at every $t$,
\begin{equation}
\psi(s)=u(\ee^{s}-1)+v(\ee^{-s}-1).
\label{eq:psiring}
\end{equation}
The first derivative at the origin, $\psi'(0)=u-v$, is the mean current. The second,
$\psi''(0)=u+v$, is the variance per unit time. It is the sum of the two rates because
forward and backward jumps both contribute to the fluctuations, even when they cancel on
average.

The rate function is $I(J)=\sup_s[sJ-\psi(s)]$. The supremum is reached where
$J=\psi'(s)=u\ee^{s}-v\ee^{-s}$, a quadratic equation for $\ee^{s}$ whose positive root is
\begin{equation}
\ee^{s}=\frac{J+\sqrt{J^2+4uv}}{2u}.
\end{equation}
At this value $u\ee^{s}+v\ee^{-s}=\sqrt{J^2+4uv}$, and substitution gives
\begin{equation}
I(J)=J\ln\frac{J+\sqrt{J^2+4uv}}{2u}-\sqrt{J^2+4uv}+u+v,
\end{equation}
which is Eq.~\eqref{eq:Iexact}.

To obtain the identity, we write $u=\kappa\ee^{A/2}$ and $v=\kappa\ee^{-A/2}$, so that
$uv=\kappa^2$ and $u+v=2\kappa\cosh(A/2)$. Write $R=\sqrt{J^2+4\kappa^2}$, which is
independent of $A$. The logarithm is
\begin{equation}
\ln\frac{J+R}{2u}
=\ln\frac{J+R}{2\kappa}-\frac{A}{2}
=\operatorname{arcsinh}\frac{J}{2\kappa}-\frac{A}{2},
\end{equation}
using $\operatorname{arcsinh}x=\ln(x+\sqrt{x^2+1})$ with $x=J/2\kappa$. Therefore
\begin{align}
I(J\mid\kappa,A)
&= J\operatorname{arcsinh}\frac{J}{2\kappa}-\frac{A}{2}J-R+2\kappa\cosh\frac{A}{2}\\
&= \left[J\operatorname{arcsinh}\frac{J}{2\kappa}-R+2\kappa\right]
 -\frac{A}{2}J+2\kappa\left[\cosh\frac{A}{2}-1\right],
\end{align}
which is \eqref{eq:identity} with $I_0$ as in \eqref{eq:I0}.

Two properties of the identity can be checked directly. At $A=0$ the last two terms
vanish and $I=I_0$, which is non-negative and vanishes only at $J=0$. For general $A$,
the unbiased cost $I_0$ is even in $J$ and the last term does not depend on $J$, so that
$I(J)-I(-J)=-AJ$. This is the fluctuation symmetry for currents in Markov jump processes
\cite{LebowitzSpohn1999}. The thermodynamic bias is therefore contained entirely in the
bilinear term.

\section{Arbitrary networks and several slow variables}
\label{app:curvmatrix}

Let the network have $d$ independent cycles, with current vector $\bm J$. Whatever the
topology, the scaled cumulant generating function $\psi(\bm s\mid h)$ is analytic by the
proposition of Sec.~\ref{sec:admissible}.  Its Hessian at $\bm s=\bm 0$ is the covariance rate of the currents,
$\Sigma(h)=\lim_{t\to\infty}t^{-1}\langle\delta\bm Q_t\,\delta\bm Q_t^{\top}\rangle$,
which we take to be positive definite. Legendre duality then makes
$I(\bm J\mid h)$ analytic near its minimum at the typical current
$\bm J_{\rm typ}(h)=\nabla\psi(\bm 0\mid h)$, with Hessian  $K(h)=\Sigma(h)^{-1}$ 
\cite{Touchette2009}. We call $K$ the current stiffness matrix. Since $I$ and its gradient
vanish at $\bm J_{\rm typ}$, its expansion begins at second order,
\begin{equation}
I(\bm J\mid h)=\tfrac12\big(\bm J-\bm J_{\rm typ}(h)\big)^{\!\top}
K\big(\bm J-\bm J_{\rm typ}(h)\big)+O\big(|\bm J-\bm J_{\rm typ}|^{3}\big).
\label{eq:Iquad}
\end{equation}
At an operating point $h_0$ where $\bm J_{\rm typ}(h_0)=\bm 0$, the typical current is of
order $\eta=h-h_0$. The cubic terms are then of third order in $\bm J$ and $\eta$, and
they do not affect the curvature at zero current. The dependence of $K$ on $h$
contributes at order $J^2\eta$, as the activity feedback does in
Sec.~\ref{sec:curvaturetheorem}, so $K$ is evaluated at $h_0$.
Expanding the product gives
$I(\bm J\mid h)=\tfrac12\bm J^{\top}K\bm J-\bm b(h)^{\top}\bm J+c_0(h)$, with
\begin{equation}
\bm b(h)=K\,\bm J_{\rm typ}(h),
\qquad
c_0(h)=\tfrac12\,\bm J_{\rm typ}^{\top}K\,\bm J_{\rm typ}.
\label{eq:bc}
\end{equation}
Contracting over $h$ at $h_0$ gives the curvature matrix, derived below for several slow
variables,
\begin{equation}
a=K-\frac{\bm b'\bm b'^{\top}}{c_0''+U''}.
\label{eq:curvmatrix}
\end{equation}
This elimination of the slow variable is the static condensation of structural mechanics
\cite{Guyan1965}, with $a$ the condensed stiffness.
For $\bm J=\bm 0$ to cease to be a local minimum of $\Phi_{\rm eff}$, $a$ must acquire a
negative eigenvalue. By Eq.~\eqref{eq:curvmatrix}, this occurs only if $\bm b'^{\top}K^{-1}\bm b'>c_0''+U''$. From \eqref{eq:bc}, however,
\begin{equation}
\bm b'^{\top}K^{-1}\bm b'
=\bm J_{\rm typ}'^{\top}K K^{-1}K\,\bm J_{\rm typ}'
=\bm J_{\rm typ}'^{\top}K\,\bm J_{\rm typ}'
=c_0''
\label{eq:generalcancel}
\end{equation}
identically, both sides being the same quadratic form. Hence $a$ is positive definite whenever $U''>0$, for any
network and any number of independent cycles.

For several slow variables, let $\bm\eta=\bm h-\bm h_0$ be the displacement of $m$ slow variables from a stable
operating point at which $\bm J_{\rm typ}(\bm h_0)=\bm 0$, with $U''$ positive definite.
To first order $\bm J_{\rm typ}=\bm J_{\rm typ}'\bm\eta$, where $\bm J_{\rm typ}'$ is the
$d\times m$ matrix of derivatives, and to second order $U=\tfrac12\bm\eta^{\top}U''\bm\eta$.
With Eq.~\eqref{eq:Iquad} and $K$ evaluated at $\bm h_0$, the total cost is the quadratic
form
\begin{equation}
I(\bm J\mid\bm h)+U(\bm h)
=\tfrac12\bm J^{\top}K\bm J-\bm\eta^{\top}\bm J_{\rm typ}'^{\top}K\bm J
+\tfrac12\bm\eta^{\top}\big(\bm J_{\rm typ}'^{\top}K\bm J_{\rm typ}'+U''\big)\bm\eta .
\end{equation}
It is minimal at
$\bm\eta_*=\big(\bm J_{\rm typ}'^{\top}K\bm J_{\rm typ}'+U''\big)^{-1}\bm J_{\rm typ}'^{\top}K\bm J$,
where it equals $\tfrac12\bm J^{\top}a\,\bm J$ with
\begin{equation}
a=K-K\bm J_{\rm typ}'\big(U''+\bm J_{\rm typ}'^{\top}K\bm J_{\rm typ}'\big)^{-1}
\bm J_{\rm typ}'^{\top}K .
\label{eq:schur}
\end{equation}
For a single slow variable, $\bm b'=K\bm J_{\rm typ}'$ and
$c_0''=\bm J_{\rm typ}'^{\top}K\bm J_{\rm typ}'$, and Eq.~\eqref{eq:schur} is
Eq.~\eqref{eq:curvmatrix}. For several slow variables, the Woodbury identity
\begin{equation}
(P+QRQ^{\top})^{-1}=P^{-1}-P^{-1}Q\big(R^{-1}+Q^{\top}P^{-1}Q\big)^{-1}Q^{\top}P^{-1},
\end{equation}
with $P=K^{-1}$, $Q=\bm J_{\rm typ}'$ and $R=U''^{-1}$, turns Eq.~\eqref{eq:schur} into
Eq.~\eqref{eq:woodbury}.
\paragraph*{Additional cycles.}
Equation~\eqref{eq:curvmatrix} has a second consequence. Its second term,
$\bm b'\bm b'^{\top}/(c_0''+U'')$, is the contribution of the feedback from the slow
variable. It is built from the single vector $\bm b'$, and a matrix of the form
$\bm b'\bm b'^{\top}$ has rank one, since
$\bm J^{\top}\bm b'\bm b'^{\top}\bm J=(\bm b'\cdot\bm J)^2$ vanishes for every current
orthogonal to $\bm b'$. On a network with $d$ independent cycles, a single slow variable
can therefore lower the curvature in only one direction of cycle space, the direction
$K^{-1}\bm b'=\bm J_{\rm typ}'$ in which the typical current moves. The curvature is
unchanged in the $d-1$ directions orthogonal to $\bm b'$. Lowering it in all directions
would require $d$ independent slow variables.
Additional cycles therefore add directions that the feedback from a single slow variable
cannot affect.

\section{Asymptotic law of the reversal point}
\label{app:scaling}

We work in units in which $k=1$ and write $u=hc$ for the forward rate of the two
carboxylating steps. At $J=0$ the loop-closing step is balanced, so that
$G=x_n/x_1=(o_c/k_c)\,y$, and Eq.~\eqref{eq:lemma} gives $z=s_Y/\leak$. Summing the
ring equations, in which $f_c$ cancels, gives $x_1=k_ay/(k_{ar}+\leak S)$, with
$S=\sum_ix_i/x_1$, so that $x_1S\le k_ay/\leak$. At the reversal
$k_a=k_a^0hc^2\to0$ as $h\to\infty$, the ring holds a vanishing fraction of the
pool, $y\to s_Y/\leak$, and the reversal condition becomes
\begin{equation}
G\simeq\frac{o_c\,s_Y}{k_c\,\leak}.
\label{eq:flipcond}
\end{equation}
The consumption of reductant by the cycle also vanishes in this limit, so that
$h\to h_{\rm env}$.

With $r=(h,1,h,1,u,u,1)$ for steps $1$ to $7$ and $o_i=q$, the steady-state
equations of $X_2,\dots,X_8$ at $J=0$ are linear, with $x_1$ as the source. We solve
them for $h\to\infty$ at fixed $u$ and then take $u\to0$, which is the order relevant
at the reversal, where $u\propto h^{-1/2}$. The equation of $X_8$ gives
$x_8=x_7/(q+\leak)$ exactly, and that of $X_7$ then gives
$x_7=u\,x_6\,(q+\leak)/[\leak+(q+\leak)^2]$. To leading order in $u$, the
equations of $X_6$ and $X_5$ give $x_6=u\,x_5/(q+\leak)$ and $x_5=x_4/(q+\leak)$.
The equation of $X_4$ gives $hx_3=x_4[\leak+(q+\leak)^2]/(q+\leak)$, so that $x_3$
is of order $x_4/h$, and the net flux of the third step is
$hx_3-qx_4=x_4\,\leak(1+q+\leak)/(q+\leak)$. The equation of $X_3$ then reads
\begin{equation}
x_4=\frac{q+\leak}{\leak\,(1+q+\leak)}\,x_2 ,
\end{equation}
or $x_4+x_5=x_2/\leak$. The forward flux of the second step equals the leak of
the pool $X_4,X_5$. Finally, the equation of $X_2$ gives
$x_2=hx_1/(1+q+\leak)$. Multiplying the ratios,
\begin{equation}
G\simeq\frac{h\,u^2}{\leak\,(q+\leak)\,(1+q+\leak)^2\,\big[\leak+(q+\leak)^2\big]} .
\end{equation}
At equilibrium $G$ would be $\prod_ir_i/o_i=h^2u^2/q^7$. The factor $h$ of the
third step is lost because the second step, whose rate does not depend on $h$,
limits the flux into the pool that the third step would otherwise enlarge in
proportion to $h$.

When $u=hc$ is inserted in Eq.~\eqref{eq:flipcond}, the factor $1/\leak$ cancels.
Restoring $k$ gives
\begin{equation}
c_{\rm flip}\simeq\Big[\frac{o_c\,s_Y}{k_c\,k}\,
\Big(q+\frac{\leak}{k}\Big)\Big(1+q+\frac{\leak}{k}\Big)^2
\Big(\frac{\leak}{k}+\Big(q+\frac{\leak}{k}\Big)^2\Big)\Big]^{1/2}
h_{\rm env}^{-3/2}.
\label{eq:cflipasym}
\end{equation}
For $\leak\ll kq^2$ this reduces to
$c_{\rm flip}\simeq(o_cs_Y/k_ck)^{1/2}q^{3/2}(1+q)\,h_{\rm env}^{-3/2}$. At the
reference parameters, Eq.~\eqref{eq:cflipasym} gives
$c_{\rm flip}h_{\rm env}^{3/2}\to0.0369$, and the full model gives $0.0372$,
$0.0370$ and $0.0370$ at $h_{\rm env}=10^2$, $10^3$ and $10^4$. The exponents in
$s_Y$, $k_c$ and $o_c$ are exactly $\pm\tfrac12$. The exponent in $\leak$ is
$0.18$ at $\leak=0.02$. It comes from the corrections in $\leak/q$ and $\leak/q^2$, the
larger of which is $\leak/q^2\simeq0.22$ here. The exponents in $q$ and $k$ are $1.48$ and
$-0.68$.

\section{Numerical methods}
\label{app:numerics}

The steady states of the full model were computed in two independent ways. The
first follows a ramp in \COtwo{} by continuation, each state being obtained from
the previous one by implicit Euler steps of increasing length followed by Newton's
method. The second uses the reduction of Sec.~\ref{sec:unique}, in which the
steady state is the single root in $h$ of the reductant balance
\eqref{eq:hbalance}, located on a logarithmic grid and refined by bisection. The
two give the same current to within $10^{-10}$ at every point compared. Reversal
points were located by bisection in $\ln c$, and the maximum of the current by a
golden-section search. The growth rate $\Lam$ is the Perron eigenvalue of a matrix
$M$ with non-negative off-diagonal entries. It was obtained by bisection, using the
property that $\lambda>\Lam$ if and only if every pivot of the Gaussian elimination
of $\lambda I-M$ is positive. The stochastic simulations use the Gillespie algorithm \cite{Gillespie1977}. The test of
the skeleton balance in Sec.~\ref{sec:balance} uses $h=c=1$, $\Omega=200$, $o_c=30$ and
ten leak rates from $\leak=0.02$ to $0.11$, with eight runs of duration $3000/k$ at each leak rate
 and the first $30\%$ of each run discarded. The two sides of the balance agree
to within $6\times10^{-4}$ for reductive currents of magnitude up to $0.24$, consistent
with the statistical error of runs of this length.

\paragraph*{Parameter sweeps.}
For the tests of Sec.~\ref{sec:flip}, all ten parameters were drawn log-uniformly, with
$q$ from $0.03$ to $3$, $k_c$, $o_c$ and $k_a^0$ from $0.1$ to $10$, $k_{ar}$ from $0.005$
to $0.5$, $h_{\rm env}$ from $0.03$ to $30$, $\gamma$ from $10^{-2}$ to $10$, $s_Y$ from
$10^{-4}$ to $1$, $\leak$ from $10^{-3}$ to $0.2$ and $c$ from $10^{-3}$ to $10$. A state
was accepted only if root finding converged with all concentrations positive and a scaled
residual below $10^{-10}$, and no state was rejected. For $24$ parameter sets, the
\COtwo{} activity was ramped over $10^{-3}\le c\le10$ in both directions. 
In two independent draws, $9$ and $16$ of these sets reverse within the ramp, and the two
branches agree to better than $10^{-11}$ on currents up to $1.4$. At $400$ further points, steady states were sought from $12$ random initial
states, both by integration and by Newton's method alone. Every point gave a single
stable steady state, with currents of magnitude from $2\times10^{-13}$ to $18$ and
residuals below $5\times10^{-13}$. For the root count, $F-\gamma h-R(h)$ was evaluated at
$1200$ values of $h$ spaced logarithmically between $10^{-7}$ and $10^{5}$.

The numerical difficulty is resolving the minimum in the slow variable. First, contractions over the slow variable are evaluated
by a grid scan followed by a bounded scalar minimization, because the optimal displacement
is of the same order as the probe current and is invisible to any fixed grid. Second,
contractions of the form
$\min_h[\,\cdot\,]$ must not be evaluated on a grid of $h$ when the question is whether the
result has more than one minimum. The lower envelope of finitely many smooth branches
shows shallow wells separated by kinks, with barriers scaling as $(\delta h)^2$, and that
artifact persists under refinement of every other grid in the calculation. The remedy is continuous
minimization over $h$. In the computation of Sec.~\ref{sec:scope} a grid in $h$ returned three
minima, and that result persisted when the current grid was refined from $19$ to $41$ points
and the transform grid from $51$ to $101$. 

The network of that computation is a ring of five states with one chord between the first and third states.
It is the smallest ring in which a single chord creates two independent cycles of
different lengths, here of three and four steps. It tests the general result of
Sec.~\ref{sec:general} and is not a model of the cycle. Every step has unit activity and
affinity $10h$, and $U(h)=\tfrac{1}{8}h^2+\tfrac{1}{4}h^4$, so that $U''(0)=1/4$. The
three minima were the origin and a pair at opposite finite currents. Along a cut from the
origin through one of the pair, the rate function was obtained at each current by solving
$\nabla\psi(\bm s)=\bm J$ with Newton's method, without interpolation, and $h$ was
minimized continuously. The minimum at finite current then disappears, and the cost rises
monotonically along the cut.

\paragraph*{Validation against Derrida's exact velocity.}
The homogeneous ring of Eq.~\eqref{eq:Iexact} is a special case of an earlier exact result.
Derrida \cite{Derrida1983} obtained the drift velocity and the diffusion constant of a
one-dimensional hopping model with \emph{arbitrary} rates of period $n$ in closed form, so
the heterogeneous ring also admits an exact treatment. Transcribed into the notation of this
paper, and recalling that $o_i$ is indexed by the edge, so that the backward rate out of
site $i$ is $o_{i-1}$ rather than $o_i$,
\begin{equation}
\mathcal{R}_i=\frac{1}{r_i}
\left[1+\sum_{k=1}^{n-1}\prod_{j=1}^{k}\frac{o_{i+j-1}}{r_{i+j}}\right],
\qquad
V=\frac{n\left[1-\prod_{i}o_i/r_i\right]}{\sum_i \mathcal{R}_i},
\label{eq:derrida}
\end{equation}
where the product in $V$ is unchanged by the shift because $\prod_i o_{i-1}=\prod_i o_i$.
Derrida's velocity $V$ equals $nJ_{\rm e}$, where $J_{\rm e}=r_ip_i-o_ip_{i+1}$ is the
steady probability current across edge $i$, the same on every edge, and $p_i$ is the
stationary probability of site $i$. We use \eqref{eq:derrida} as an
independent check on the methods of this paper. Across random heterogeneous rings with $n=3$ to $12$, Derrida's $V$, $nJ_{\rm e}$ from
the master equation, and the mean current read from the tilted generator agree to a worst
relative spread of $1.6\times10^{-6}$, the residual being the finite-difference step in
the third route. The first two agree to one part in $10^{15}$. The agreement persists when one step
is slowed by a factor of $10^3$. Derrida's companion expression for the diffusion constant gives the variance rate of the
current, and hence its stiffness $K$ of Appendix~\ref{app:curvmatrix}, in closed form for
a heterogeneous ring.

The Fortran code used in this work will be made publicly available on GitHub or can be requested from the corresponding author.

\bibliographystyle{apsrev4-2}
\bibliography{tca_rtca_autocatalytic_transition-Dec07}

@article{Evans1966,
  author  = {Evans, M. C. W. and Buchanan, B. B. and Arnon, D. I.},
  title   = {A new ferredoxin-dependent carbon reduction cycle in a photosynthetic bacterium},
  journal = {Proc. Natl. Acad. Sci. U.S.A.},
  volume  = {55},
  number  = {4},
  pages   = {928--934},
  year    = {1966},
  doi     = {10.1073/pnas.55.4.928}
}

@article{SmithMorowitz2004,
  author  = {Smith, Eric and Morowitz, Harold J.},
  title   = {Universality in intermediary metabolism},
  journal = {Proc. Natl. Acad. Sci. U.S.A.},
  volume  = {101},
  number  = {36},
  pages   = {13168--13173},
  year    = {2004},
  doi     = {10.1073/pnas.0404922101}
}

@article{Berg2010,
  author  = {Berg, Ivan A. and Kockelkorn, Daniel and Ramos-Vera, W. Hugo and Say, Rafael F.
             and Zarzycki, Jan and H{\"u}gler, Michael and Alber, Birgit E. and Fuchs, Georg},
  title   = {Autotrophic carbon fixation in archaea},
  journal = {Nat. Rev. Microbiol.},
  volume  = {8},
  number  = {6},
  pages   = {447--460},
  year    = {2010},
  doi     = {10.1038/nrmicro2365}
}

@article{Fuchs2011,
  author  = {Fuchs, Georg},
  title   = {Alternative pathways of carbon dioxide fixation: insights into the early
             evolution of life?},
  journal = {Annu. Rev. Microbiol.},
  volume  = {65},
  pages   = {631--658},
  year    = {2011},
  doi     = {10.1146/annurev-micro-090110-102801}
}

@article{BraakmanSmith2012,
  author  = {Braakman, Rogier and Smith, Eric},
  title   = {The emergence and early evolution of biological carbon-fixation},
  journal = {PLoS Comput. Biol.},
  volume  = {8},
  number  = {4},
  pages   = {e1002455},
  year    = {2012},
  doi     = {10.1371/journal.pcbi.1002455}
}

@article{BarEven2012,
  author  = {Bar-Even, Arren and Noor, Elad and Milo, Ron},
  title   = {Thermodynamic constraints shape the structure of carbon fixation pathways},
  journal = {Biochim. Biophys. Acta Bioenerg.},
  volume  = {1817},
  number  = {9},
  pages   = {1646--1659},
  year    = {2012},
  doi     = {10.1016/j.bbabio.2012.05.002}
}

@article{Muchowska2017,
  author  = {Muchowska, Kamila B. and Varma, Sreejith J. and Chevallot-Beroux, Elodie
             and Lethuillier-Karl, Lucas and Li, Guang and Moran, Joseph},
  title   = {Metals promote sequences of the reverse {K}rebs cycle},
  journal = {Nat. Ecol. Evol.},
  volume  = {1},
  number  = {11},
  pages   = {1716--1721},
  year    = {2017},
  doi     = {10.1038/s41559-017-0311-7}
}

@article{Muchowska2019,
  author  = {Muchowska, Kamila B. and Varma, Sreejith J. and Moran, Joseph},
  title   = {Synthesis and breakdown of universal metabolic precursors promoted by iron},
  journal = {Nature},
  volume  = {569},
  number  = {7754},
  pages   = {104--107},
  year    = {2019},
  doi     = {10.1038/s41586-019-1151-1}
}

@article{Mall2018,
  author  = {Mall, Achim and Sobotta, Jessica and Huber, Claudia and Tschirner, Carolin
             and Kowarschik, Stefanie and B{\'a}cnik, Karla and Mergelsberg, Mario
             and Boll, Matthias and M{\"u}ller, Michael and Eisenreich, Wolfgang
             and Berg, Ivan A.},
  title   = {Reversibility of citrate synthase allows autotrophic growth of a
             thermophilic bacterium},
  journal = {Science},
  volume  = {359},
  number  = {6375},
  pages   = {563--567},
  year    = {2018},
  doi     = {10.1126/science.aao2410}
}

@article{Nunoura2018,
  author  = {Nunoura, Takuro and Chikaraishi, Yoshito and Izaki, Rikihisa and Suwa, Takuro
             and Sato, Takaaki and Harada, Tomoyo and Mori, Koji and Kato, Yuki
             and Miyazaki, Masayuki and Shimamura, Shigeru and Yanagawa, Katsunori
             and Shuto, Aya and Ohkouchi, Naohiko and Fujita, Norio and Takaki, Yoshihiro
             and Atomi, Haruyuki and Takai, Ken},
  title   = {A primordial and reversible {TCA} cycle in a facultatively
             chemolithoautotrophic thermophile},
  journal = {Science},
  volume  = {359},
  number  = {6375},
  pages   = {559--563},
  year    = {2018},
  doi     = {10.1126/science.aao3407}
}

@article{Steffens2021,
  author  = {Steffens, Lydia and Pettinato, Eugenio and Steiner, Thomas M. and Mall, Achim
             and K{\"o}nig, Simone and Eisenreich, Wolfgang and Berg, Ivan A.},
  title   = {High {CO$_2$} levels drive the {TCA} cycle backwards towards autotrophy},
  journal = {Nature},
  volume  = {592},
  number  = {7856},
  pages   = {784--788},
  year    = {2021},
  doi     = {10.1038/s41586-021-03456-9}
}

@article{Blokhuis2020,
  author  = {Blokhuis, Alex and Lacoste, David and Nghe, Philippe},
  title   = {Universal motifs and the diversity of autocatalytic systems},
  journal = {Proc. Natl. Acad. Sci. U.S.A.},
  volume  = {117},
  number  = {41},
  pages   = {25230--25236},
  year    = {2020},
  doi     = {10.1073/pnas.2013527117}
}

@article{Barenholz2017,
  author  = {Barenholz, Uri and Davidi, Dan and Reznik, Ed and Bar-On, Yinon
             and Antonovsky, Niv and Noor, Elad and Milo, Ron},
  title   = {Design principles of autocatalytic cycles constrain enzyme kinetics and
             force low substrate saturation at flux branch points},
  journal = {eLife},
  volume  = {6},
  pages   = {e20667},
  year    = {2017},
  doi     = {10.7554/eLife.20667}
}

@article{Schnakenberg1976,
  author  = {Schnakenberg, J.},
  title   = {Network theory of microscopic and macroscopic behavior of master equation
             systems},
  journal = {Rev. Mod. Phys.},
  volume  = {48},
  number  = {4},
  pages   = {571--585},
  year    = {1976},
  doi     = {10.1103/RevModPhys.48.571}
}

@book{Hill1989,
  author    = {Hill, Terrell L.},
  title     = {Free Energy Transduction and Biochemical Cycle Kinetics},
  publisher = {Springer},
  address   = {New York},
  year      = {1989}
}

@article{Seifert2012,
  author  = {Seifert, Udo},
  title   = {Stochastic thermodynamics, fluctuation theorems and molecular machines},
  journal = {Rep. Prog. Phys.},
  volume  = {75},
  number  = {12},
  pages   = {126001},
  year    = {2012},
  doi     = {10.1088/0034-4885/75/12/126001}
}

@article{Touchette2009,
  author  = {Touchette, Hugo},
  title   = {The large deviation approach to statistical mechanics},
  journal = {Phys. Rep.},
  volume  = {478},
  number  = {1-3},
  pages   = {1--69},
  year    = {2009},
  doi     = {10.1016/j.physrep.2009.05.002}
}

@article{Bertini2015,
  author  = {Bertini, Lorenzo and De Sole, Alberto and Gabrielli, Davide
             and Jona-Lasinio, Giovanni and Landim, Claudio},
  title   = {Macroscopic fluctuation theory},
  journal = {Rev. Mod. Phys.},
  volume  = {87},
  number  = {2},
  pages   = {593--636},
  year    = {2015},
  doi     = {10.1103/RevModPhys.87.593}
}

@article{LebowitzSpohn1999,
  author  = {Lebowitz, Joel L. and Spohn, Herbert},
  title   = {A {G}allavotti--{C}ohen-type symmetry in the large deviation functional for
             stochastic dynamics},
  journal = {J. Stat. Phys.},
  volume  = {95},
  number  = {1-2},
  pages   = {333--365},
  year    = {1999},
  doi     = {10.1023/A:1004589714161}
}

@article{Qian2007,
  author  = {Qian, Hong},
  title   = {Phosphorylation energy hypothesis: open chemical systems and their
             biological functions},
  journal = {Annu. Rev. Phys. Chem.},
  volume  = {58},
  pages   = {113--142},
  year    = {2007},
  doi     = {10.1146/annurev.physchem.58.032806.104550}
}

@article{RaoEsposito2016,
  author  = {Rao, Riccardo and Esposito, Massimiliano},
  title   = {Nonequilibrium thermodynamics of chemical reaction networks: wisdom from
             stochastic thermodynamics},
  journal = {Phys. Rev. X},
  volume  = {6},
  number  = {4},
  pages   = {041064},
  year    = {2016},
  doi     = {10.1103/PhysRevX.6.041064}
}

@article{PolettiniEsposito2014,
  author  = {Polettini, Matteo and Esposito, Massimiliano},
  title   = {Irreversible thermodynamics of open chemical networks. {I}. {E}mergent cycles
             and broken conservation laws},
  journal = {J. Chem. Phys.},
  volume  = {141},
  number  = {2},
  pages   = {024117},
  year    = {2014},
  doi     = {10.1063/1.4886396}
}

@article{Gillespie1977,
  author  = {Gillespie, Daniel T.},
  title   = {Exact stochastic simulation of coupled chemical reactions},
  journal = {J. Phys. Chem.},
  volume  = {81},
  number  = {25},
  pages   = {2340--2361},
  year    = {1977},
  doi     = {10.1021/j100540a008}
}

@book{vanKampen2007,
  author    = {van Kampen, N. G.},
  title     = {Stochastic Processes in Physics and Chemistry},
  edition   = {3},
  publisher = {North-Holland},
  address   = {Amsterdam},
  year      = {2007}
}

@article{Kauffman1986,
  author  = {Kauffman, Stuart A.},
  title   = {Autocatalytic sets of proteins},
  journal = {J. Theor. Biol.},
  volume  = {119},
  number  = {1},
  pages   = {1--24},
  year    = {1986},
  doi     = {10.1016/S0022-5193(86)80047-9}
}

@article{HordijkSteel2004,
  author  = {Hordijk, Wim and Steel, Mike},
  title   = {Detecting autocatalytic, self-sustaining sets in chemical reaction systems},
  journal = {J. Theor. Biol.},
  volume  = {227},
  number  = {4},
  pages   = {451--461},
  year    = {2004},
  doi     = {10.1016/j.jtbi.2003.11.020}
}

@article{Vasas2010,
  author  = {Vasas, Vera and Szathm{\'a}ry, E{\"o}rs and Santos, Mauro},
  title   = {Lack of evolvability in self-sustaining autocatalytic networks constrains
             metabolism-first scenarios for the origin of life},
  journal = {Proc. Natl. Acad. Sci. U.S.A.},
  volume  = {107},
  number  = {4},
  pages   = {1470--1475},
  year    = {2010},
  doi     = {10.1073/pnas.0912628107}
}

@article{Wachtershauser1990,
  author  = {W{\"a}chtersh{\"a}user, G{\"u}nter},
  title   = {Evolution of the first metabolic cycles},
  journal = {Proc. Natl. Acad. Sci. U.S.A.},
  volume  = {87},
  number  = {1},
  pages   = {200--204},
  year    = {1990},
  doi     = {10.1073/pnas.87.1.200}
}

@article{Wise2011,
  author  = {Wise, David R. and Ward, Patrick S. and Shay, Jessica E. S. and Cross, Justin R.
             and Gruber, Joshua J. and Sachdeva, Uma M. and Platt, Jessica M.
             and DeMatteo, Raymond G. and Simon, M. Celeste and Thompson, Craig B.},
  title   = {Hypoxia promotes isocitrate dehydrogenase-dependent carboxylation of
             $\alpha$-ketoglutarate to citrate to support cell growth},
  journal = {Proc. Natl. Acad. Sci. U.S.A.},
  volume  = {108},
  number  = {49},
  pages   = {19611--19616},
  year    = {2011},
  doi     = {10.1073/pnas.1117773108}
}

@article{Metallo2012,
  author  = {Metallo, Christian M. and Gameiro, Paulo A. and Bell, Eric L.
             and Mattaini, Katherine R. and Yang, Juanjuan and Hiller, Karsten
             and Jewell, Christopher M. and Johnson, Zachary R. and Irvine, Darrell J.
             and Guarente, Leonard and Kelleher, Joanne K. and Vander Heiden, Matthew G.
             and Iliopoulos, Othon and Stephanopoulos, Gregory},
  title   = {Reductive glutamine metabolism by {IDH1} mediates lipogenesis under hypoxia},
  journal = {Nature},
  volume  = {481},
  number  = {7381},
  pages   = {380--384},
  year    = {2012},
  doi     = {10.1038/nature10602}
}

@article{Mullen2012,
  author  = {Mullen, Andrew R. and Wheaton, William W. and Jin, Eunsook S.
             and Chen, Pei-Hsuan and Sullivan, Lucas B. and Cheng, Tzuling
             and Yang, Youfeng and Linehan, W. Marston and Chandel, Navdeep S.
             and DeBerardinis, Ralph J.},
  title   = {Reductive carboxylation supports growth in tumour cells with defective
             mitochondria},
  journal = {Nature},
  volume  = {481},
  number  = {7381},
  pages   = {385--388},
  year    = {2012},
  doi     = {10.1038/nature10642}
}

@article{Derrida1983,
  author  = {Derrida, B.},
  title   = {Velocity and diffusion constant of a periodic one-dimensional hopping model},
  journal = {J. Stat. Phys.},
  volume  = {31},
  number  = {3},
  pages   = {433--450},
  year    = {1983},
  doi     = {10.1007/BF01019492}
}

@article{DerridaPomeau1982,
  author  = {Derrida, B. and Pomeau, Y.},
  title   = {Classical diffusion on a random chain},
  journal = {Phys. Rev. Lett.},
  volume  = {48},
  number  = {9},
  pages   = {627--630},
  year    = {1982},
  doi     = {10.1103/PhysRevLett.48.627}
}

@article{Sinai1982,
  author  = {Sinai, Ya. G.},
  title   = {The limiting behavior of a one-dimensional random walk in a random medium},
  journal = {Theory Probab. Appl.},
  volume  = {27},
  number  = {2},
  pages   = {256--268},
  year    = {1982},
  doi     = {10.1137/1127028}
}

@article{BouchaudGeorges1990,
  author  = {Bouchaud, Jean-Philippe and Georges, Antoine},
  title   = {Anomalous diffusion in disordered media: statistical mechanisms, models and
             physical applications},
  journal = {Phys. Rep.},
  volume  = {195},
  number  = {4-5},
  pages   = {127--293},
  year    = {1990},
  doi     = {10.1016/0370-1573(90)90099-N}
}

@article{ReznikSegre2010,
  author  = {Reznik, Ed and Segr{\`e}, Daniel},
  title   = {On the stability of metabolic cycles},
  journal = {J. Theor. Biol.},
  volume  = {266},
  number  = {4},
  pages   = {536--549},
  year    = {2010},
  doi     = {10.1016/j.jtbi.2010.07.023}
}

@article{Reznik2013,
  author  = {Reznik, Ed and Watson, Alex and Chaudhary, Osman},
  title   = {The stubborn roots of metabolic cycles},
  journal = {J. R. Soc. Interface},
  volume  = {10},
  number  = {83},
  pages   = {20130087},
  year    = {2013},
  doi     = {10.1098/rsif.2013.0087}
}

@article{Juelicher1997,
  author  = {J{\"u}licher, Frank and Ajdari, Armand and Prost, Jacques},
  title   = {Modeling molecular motors},
  journal = {Rev. Mod. Phys.},
  volume  = {69},
  number  = {4},
  pages   = {1269--1281},
  year    = {1997},
  doi     = {10.1103/RevModPhys.69.1269}
}

@article{Qian2006,
  author  = {Qian, Hong},
  title   = {Open-system nonequilibrium steady state: statistical thermodynamics,
             fluctuations, and chemical oscillations},
  journal = {J. Phys. Chem. B},
  volume  = {110},
  number  = {31},
  pages   = {15063--15074},
  year    = {2006},
  doi     = {10.1021/jp061858z}
}

@misc{DynamicalReversal,
  author = {Chaieb, Sahraoui and Attal, Romain},
  title  = {The {Krebs} cycle reversal through a subcritical bifurcation},
  note   = {under review at J. R. Soc. Interface},
  year   = {2026}
}

@article{Wittig2018,
  author  = {Wittig, Ulrike and Rey, Maja and Weidemann, Andreas and Kania, Renate
             and M{\"u}ller, Wolfgang},
  title   = {{SABIO-RK}: an updated resource for manually curated biochemical reaction
             kinetics},
  journal = {Nucleic Acids Res.},
  volume  = {46},
  number  = {D1},
  pages   = {D656--D660},
  year    = {2018},
  doi     = {10.1093/nar/gkx1065}
}

@article{Hauenstein2026,
  author  = {Hauenstein, Julia and Jeske, Lisa and J{\"a}de, Antje and Krull, Mathias
             and D{\"u}mmer, Katrin and Koblitz, Julia and Tietz, Anja and Jahn, Dieter
             and Reimer, Lorenz Christian and Bunk, Boyke},
  title   = {{BRENDA} in 2026: a {Global Core Biodata Resource} for functional enzyme and
             metabolic data within the {DSMZ Digital Diversity}},
  journal = {Nucleic Acids Res.},
  volume  = {54},
  number  = {D1},
  pages   = {D527--D534},
  year    = {2026},
  doi     = {10.1093/nar/gkaf1113}
}

@article{BodineauDerrida2005,
  author  = {Bodineau, Thierry and Derrida, Bernard},
  title   = {Distribution of current in nonequilibrium diffusive systems and phase
             transitions},
  journal = {Phys. Rev. E},
  volume  = {72},
  number  = {6},
  pages   = {066110},
  year    = {2005},
  doi     = {10.1103/PhysRevE.72.066110}
}

@article{BaekKafriLecomte2017,
  author  = {Baek, Yongjoo and Kafri, Yariv and Lecomte, Vivien},
  title   = {Dynamical symmetry breaking and phase transitions in driven diffusive
             systems},
  journal = {Phys. Rev. Lett.},
  volume  = {118},
  number  = {3},
  pages   = {030604},
  year    = {2017},
  doi     = {10.1103/PhysRevLett.118.030604}
}

@article{TsobgniNyawoTouchette2016,
  author  = {Tsobgni Nyawo, Pelerine and Touchette, Hugo},
  title   = {Large deviations of the current for driven periodic diffusions},
  journal = {Phys. Rev. E},
  volume  = {94},
  number  = {3},
  pages   = {032101},
  year    = {2016},
  doi     = {10.1103/PhysRevE.94.032101}
}

@article{Whitelam2018,
  author  = {Whitelam, Stephen},
  title   = {Large deviations in the presence of cooperativity and slow dynamics},
  journal = {Phys. Rev. E},
  volume  = {97},
  number  = {6},
  pages   = {062109},
  year    = {2018},
  doi     = {10.1103/PhysRevE.97.062109}
}

@article{AvanziniEsposito2022,
  author  = {Avanzini, Francesco and Esposito, Massimiliano},
  title   = {Thermodynamics of concentration vs flux control in chemical reaction
             networks},
  journal = {J. Chem. Phys.},
  volume  = {156},
  number  = {1},
  pages   = {014116},
  year    = {2022},
  doi     = {10.1063/5.0076134}
}

@article{NguyenSeifert2020,
  author  = {Nguyen, Basile and Seifert, Udo},
  title   = {Exponential volume dependence of entropy-current fluctuations at first-order
             phase transitions in chemical reaction networks},
  journal = {Phys. Rev. E},
  volume  = {102},
  number  = {2},
  pages   = {022101},
  year    = {2020},
  doi     = {10.1103/PhysRevE.102.022101}
}

@article{RemleinSeifert2024,
  author  = {Remlein, Benedikt and Seifert, Udo},
  title   = {Nonequilibrium fluctuations of chemical reaction networks at criticality: The
             {S}chl{\"o}gl model as paradigmatic case},
  journal = {J. Chem. Phys.},
  volume  = {160},
  number  = {13},
  pages   = {134103},
  year    = {2024},
  doi     = {10.1063/5.0203659}
}

@article{Sumi2021,
  author  = {Sumi, Tomonari and Harada, Kazuhiro},
  title   = {Kinetics of the ancestral carbon metabolism pathways in deep-branching bacteria
             and archaea},
  journal = {Commun. Chem.},
  volume  = {4},
  pages   = {149},
  year    = {2021},
  doi     = {10.1038/s42004-021-00585-0}
}

@article{Nandan2026,
  author  = {Nandan, Praneet and Nghe, Philippe and Unterberger, J{\'e}r{\'e}mie},
  title   = {Autocatalytic cores in the diluted regime: classification and properties},
  journal = {J. Math. Biol.},
  volume  = {92},
  number  = {3},
  pages   = {36},
  year    = {2026},
  doi     = {10.1007/s00285-026-02357-7}
}

@inbook{landau1980statistical_ch14,
  title={Statistical Physics, Part 1: Course of Theoretical Physics, Volume 5},
  author={Landau, Lev Davidovich and Lifshitz, Evgenii Mikhailovich},
  chapter={14},
  edition={3rd},
  year={1980},
  publisher={Butterworth-Heinemann},
  address={Oxford}
}

@article{PrivmanFisher1983,
  author  = {Privman, Vladimir and Fisher, Michael E.},
  title   = {Finite-size effects at first-order transitions},
  journal = {J. Stat. Phys.},
  volume  = {33},
  pages   = {385--417},
  year    = {1983},
  doi     = {10.1007/BF01009803}
}

@book{Cardy1988,
  editor    = {Cardy, John L.},
  title     = {Finite-Size Scaling},
  series    = {Current Physics--Sources and Comments},
  volume    = {2},
  publisher = {North-Holland},
  address   = {Amsterdam},
  year      = {1988}
}

@article{Jack2020,
  author  = {Jack, Robert L.},
  title   = {Ergodicity and large deviations in physical systems with stochastic dynamics},
  journal = {Eur. Phys. J. B},
  volume  = {93},
  pages   = {74},
  year    = {2020},
  doi     = {10.1140/epjb/e2020-100605-3}
}

@book{Haken1983,
  author    = {Haken, Hermann},
  title     = {Synergetics: An Introduction},
  edition   = {3},
  publisher = {Springer},
  address   = {Berlin},
  year      = {1983}
}

@article{Guyan1965,
  author  = {Guyan, Robert J.},
  title   = {Reduction of stiffness and mass matrices},
  journal = {AIAA J.},
  volume  = {3},
  number  = {2},
  pages   = {380},
  year    = {1965},
  doi     = {10.2514/3.2874}
}

@article{Paulino2024,
  author  = {Paulino, Paulo J. and Lesanovsky, Igor and Carollo, Federico},
  title   = {Large deviation full counting statistics in adiabatic open quantum dynamics},
  journal = {Phys. Rev. Lett.},
  volume  = {132},
  pages   = {260402},
  year    = {2024},
  doi     = {10.1103/PhysRevLett.132.260402}
}

@article{Fendt2013,
  author  = {Fendt, Sarah-Maria and Bell, Eric L. and Keibler, Mark A. and
             Olenchock, Benjamin A. and Mayers, Jared R. and Wasylenko, Thomas M.
             and Vokes, Natalie I. and Guarente, Leonard and Vander Heiden,
             Matthew G. and Stephanopoulos, Gregory},
  title   = {Reductive glutamine metabolism is a function of the
             $\alpha$-ketoglutarate to citrate ratio in cells},
  journal = {Nat. Commun.},
  volume  = {4},
  pages   = {2236},
  year    = {2013},
  doi     = {10.1038/ncomms3236}
}

@article{Owen2002,
  author  = {Owen, Oliver E. and Kalhan, Satish C. and Hanson, Richard W.},
  title   = {The key role of anaplerosis and cataplerosis for citric acid cycle function},
  journal = {J. Biol. Chem.},
  volume  = {277},
  number  = {34},
  pages   = {30409--30412},
  year    = {2002},
  doi     = {10.1074/jbc.R200006200}
}

@book{Lehninger2013,
  author    = {Nelson, David L. and Cox, Michael M.},
  title     = {Lehninger Principles of Biochemistry},
  edition   = {6},
  publisher = {W. H. Freeman},
  address   = {New York},
  year      = {2013}
}

@book{Lehninger1965,
  author    = {Lehninger, Albert L.},
  title     = {Bioenergetics: The Molecular Basis of Biological Energy Transformations},
  publisher = {W. A. Benjamin},
  address   = {New York},
  year      = {1965}
}

@article{Steuer2006,
  author  = {Steuer, Ralf and Gross, Thilo and Selbig, Joachim and Blasius, Bernd},
  title   = {Structural kinetic modeling of metabolic networks},
  journal = {Proc. Natl. Acad. Sci. U.S.A.},
  volume  = {103},
  number  = {32},
  pages   = {11868--11873},
  year    = {2006},
  doi     = {10.1073/pnas.0600013103}
}

@article{JainKrishna1998,
  author  = {Jain, Sanjay and Krishna, Sandeep},
  title   = {Autocatalytic sets and the growth of complexity in an evolutionary model},
  journal = {Phys. Rev. Lett.},
  volume  = {81},
  number  = {25},
  pages   = {5684--5687},
  year    = {1998},
  doi     = {10.1103/PhysRevLett.81.5684}
}

@article{Partikian1998,
  author  = {Partikian, Arthur and {\"O}lveczky, Bence and Swaminathan, R. and
             Li, Yuxin and Verkman, A. S.},
  title   = {Rapid diffusion of green fluorescent protein in the mitochondrial matrix},
  journal = {J. Cell Biol.},
  volume  = {140},
  pages   = {821--829},
  year    = {1998},
  doi     = {10.1083/jcb.140.4.821}
}

@article{Huynen1999,
  author  = {Huynen, Martijn A. and Dandekar, Thomas and Bork, Peer},
  title   = {Variation and evolution of the citric-acid cycle: a genomic perspective},
  journal = {Trends Microbiol.},
  volume  = {7},
  pages   = {281--291},
  year    = {1999},
  doi     = {10.1016/S0966-842X(99)01539-5}
}

@book{SmithMorowitz2016,
  author    = {Smith, Eric and Morowitz, Harold J.},
  title     = {The Origin and Nature of Life on Earth: The Emergence of the Fourth Geosphere},
  publisher = {Cambridge University Press},
  address   = {Cambridge},
  year      = {2016},
  doi       = {10.1017/CBO9781316348772}
}

@article{Tang2010,
  author  = {Tang, Kuo-Hsiang and Blankenship, Robert E.},
  title   = {Both forward and reverse {TCA} cycles operate in green sulfur bacteria},
  journal = {J. Biol. Chem.},
  volume  = {285},
  number  = {46},
  pages   = {35848--35854},
  year    = {2010},
  doi     = {10.1074/jbc.M110.157834}
}

@article{Feng2010,
  author  = {Feng, Xueyang and Tang, Kuo-Hsiang and Blankenship, Robert E. and Tang, Yinjie J.},
  title   = {Metabolic flux analysis of the mixotrophic metabolisms in the green sulfur bacterium
             {\textit{Chlorobaculum tepidum}}},
  journal = {J. Biol. Chem.},
  volume  = {285},
  number  = {50},
  pages   = {39544--39550},
  year    = {2010},
  doi     = {10.1074/jbc.M110.162958}
}

\end{document}